\documentclass{article}

\usepackage{arxiv, xcolor}
\usepackage{mathtools} 
\usepackage{bm} 

\usepackage[utf8]{inputenc} 
\usepackage[T1]{fontenc}    
\usepackage{hyperref}       
\usepackage{url}            
\usepackage{booktabs}       
\usepackage{amsfonts}       
\usepackage{nicefrac}       
\usepackage{microtype}      
\usepackage{lipsum}		
\usepackage{graphicx}
\usepackage{natbib}
\usepackage{doi}

\usepackage{amsmath,amsthm,amssymb}
\usepackage{mathrsfs}
\usepackage{graphicx}
\usepackage{float}
\usepackage{subfigure}
\usepackage{algorithm}
\usepackage{algorithmic}
\usepackage{multirow}

\title{Bayesian Inference for Animal Movement Model with Application to Acoustically Tagged Fish Data}

\author{ 
    \href{https://orcid.org/0009-0005-5048-6795}{\includegraphics[scale=0.06]{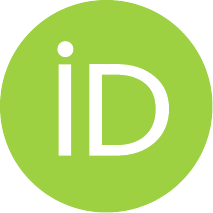}\hspace{1mm}Mahshid Ahmadian}$^{1}$\thanks{Corresponding author. \texttt{mahmadian@ametsoc.org}} \And
    \href{https://orcid.org/0000-0003-0755-6899}{\includegraphics[scale=0.06]{orcid.pdf}\hspace{1mm}Edward L. Boone}$^2$ \And
    \href{https://orcid.org/0000-0003-4219-1645}{\includegraphics[scale=0.06]{orcid.pdf}\hspace{1mm}Grace S. Chiu}$^{2,3}$ 
    \vspace{2mm} \\
    $^1$American Meteorological Society\\
    Washington, DC 20005 \\
    \vspace{1mm} \\
    $^2$Department of Mathematics and Statistics\\
    Virginia Commonwealth University, Richmond, VA 23220 \\
    \vspace{1mm} \\
    $^3$William \& Mary's Batten School of Coastal \& Marine Sciences\\
    Virginia Institute of Marine Science, Gloucester Point, VA 23062
}

\date{}

\renewcommand{\headeright}{Preprint}
\renewcommand{\shorttitle}{Bayesian Trajectory Imputation of Acoustically Tagged Fish}

\hypersetup{
  pdftitle={Bayesian Trajectory Imputation of Acoustically Tagged Fish},
  pdfsubject={stat.ME, stat.AP},
  pdfauthor={Mahshid Ahmadian, Edward L. Boone, Grace S. Chiu},
  pdfkeywords={Bayesian inference, MCMC, acoustic telemetry, movement ecology, trajectory imputation, von Mises distribution, spatiotemporal modeling}
}

\begin{document}
\maketitle

\begin{abstract}
We propose a Bayesian framework for inferring the continuous-time location of animals tracked by acoustic telemetry from the sparse, sporadic detection record produced when a tagged individual passes within the detection radius of a stationary receiver. The data carry a dual information structure that has received limited attention in the movement-modeling literature: a detection identifies an approximate location, while every non-detecting receiver in the network simultaneously rules out a region of space. We embed this structure in a spatiotemporal probability model with von Mises angular noise, replacing the normal directional component used in earlier work \citep{ahmadian2026}, and we impose land-barrier and receiver-exclusion constraints through segment-based rejection sampling. Posterior inference is carried out via a hybrid Gibbs--Metropolis-Hastings algorithm in which the receiver-dispersion variance is updated by conjugate Gibbs sampling and the three movement parameters by individually tuned Metropolis-Hastings steps. We validate the framework through an oracle simulation study on synthetic receiver networks and synthetic trajectories, and we apply it to acoustic detections of cobia (\emph{Rachycentron canadum}) in Chesapeake Bay 
in eastern USA. 
\end{abstract}


\section{Introduction}

Understanding movement patterns of marine animals is essential for ecologically informed fisheries management, habitat conservation, and population dynamics modeling \citep{Dingle2007}. Acoustic telemetry, in which implanted transmitters are detected by networks of stationary receivers, has become a foundational tool for studying movement in coastal and nearshore environments where satellite-based tracking is impractical. However, the resulting data are incomplete, meaning a tagged animal is observed only when it passes within the detection radius of a receiver, leaving the trajectory between consecutive detections entirely unobserved. The statistical problem of reconstructing complete trajectories from these sparse, spatially imprecise records while respecting the physical constraints of the environment has attracted growing interest in movement ecology and spatial statistics.
 
Acoustic telemetry itself has expanded rapidly over the past two decades, from small, localized arrays into ocean-scale collaborative networks that now generate billions of detection events per year \citep{ref12, ref13, ref42, nref39}. The technology rests on a simple physical principle: an acoustic transmitter emits a 
train of pulses
at regular intervals, and any stationary receiver within range records the detection. The effective detection range is far from constant because it varies with depth, salinity, temperature, and environmental noise \citep{ref15, ref23, ref24, Kessel2014, Scherrer2018, new_cobia_ref1}. Many range-testing studies show that nominal manufacturer specifications often overstate field performance, and analyses that fail to account for variation in detection probability across the network can substantially bias inference about animal movement \citep{ref15, Young2020, new_cobia_ref1}.
 
The statistical analysis of acoustic detection data has developed along two main lines. One side treats the detection record itself as the answer. Rather than asking where the fish went between consecutive detections, it summarizes the detections directly without attempting to reconstruct the path \citep{ref32, ref47, ref58, riley2022}. The other side treats the fish's true movement as a hidden process that we never observe directly. The detections are noisy, intermittent observations of an animal that is actually moving, and this approach uses hierarchical or state-space models to infer both the path and the movement parameters \citep{ref7, ref16, ref17, ref40, Pedersen2013, ref53, new_cobia_ref2}. The state-space framework, surveyed in detail by \cite{new_cobia_ref2}, 
has become particularly influential because it separates the biological process from the observation mechanism. Within this framework, continuous-time correlated random walks \citep{ref53}, hidden Markov models for behavioral state-switching \citep{ref18, ref35}, and Brownian-bridge models for trajectory interpolation \citep{ref33, ref34} are now standard tools. Recent extensions incorporate environmental covariates \citep{new_cobia_ref3}, accommodate non-Gaussian observation errors \citep{added8}, and use machine learning components to handle complex movement patterns \citep{ref56, ref62}. What remains comparatively underdeveloped is the explicit treatment of non-detections as a distinct source of spatial information: most state-space approaches model only where the animal was observed, not where the configuration of the receiver array implies it could not have been.
 
\cite{ahmadian2026}
reviews
challenges associated with acoustic telemetry and
proposes
a probability model to facilitate statistical inference that is tailored to address those challenges.
This work
explicitly accounts for land barriers and receiver detection zones, and
prior predictive simulations using logically formulated prior distributions for model parameters produce trajectories
that resemble
ecologically plausible movement patterns.
Building on \cite{ahmadian2026}, the present paper develops a complete Bayesian inference framework that estimates the four model parameters from observed acoustic detections and simultaneously imputes the unobserved portions of each fish's trajectory through posterior predictive sampling. Our 
methodological
contribution is threefold. First, we replace the normal distribution previously used for angular deviations with the von Mises distribution, the natural analog of the normal distribution on the circle \citep{chap4ref1}. The von Mises distribution provides a probabilistically coherent treatment of directional
movements,
with a concentration parameter that
naturally translates to
precision. Second, we develop a hybrid Gibbs--Metropolis-Hastings algorithm that exploits the conjugacy of one parameter for efficient Gibbs sampling while updating the remaining parameters through individually tuned Metropolis-Hastings steps, with full trajectory imputation occurring through segment-based rejection sampling that enforces both land-barrier and receiver-exclusion constraints. Third, we evaluate the proposed model through an extensive oracle simulation study 
to demonstrate the utility of our modeling and inference framework.

In particular, for our oracle simulation study (Section~\ref{sec:oracle}), synthetic trajectories are generated under known parameter values and a synthetic receiver network mimicking the spatial characteristics of the acoustic receiver array of \cite{ahmadian2026}, located in Chesapeake Bay, Virginia, in mid-Atlantic USA. Our simulations demonstrate that all model parameters can be recovered through credible intervals. A held-out test set evaluates predictive coverage of the posterior predictive credible regions, and a likelihood-based ranking analysis confirms that the model meaningfully discriminates between plausible and implausible trajectories. We then apply the framework to a real dataset of $38$ cobia (\emph{Rachycentron canadum}) tracked by the same Chesapeake Bay receiver array between $2017$ and $2023$ (Section~\ref{sec:realdata}). Cobia is an important fish species that supports recreational and commercial fisheries along the US Atlantic coast, and their seasonal use of Chesapeake Bay as foraging habitat makes fine-scale movement reconstruction directly relevant to ongoing resource management efforts.
 
We believe that the
data
structure
exemplified by our cobia dataset---the simultaneous knowledge of presence (where detections occurred) and absence (where the fish must not have been during unobserved periods)---has received limited attention in the literature
prior to our present work. Although \cite{Pedersen2013} incorporated detection and non-detection information through a state-space framework,
their approach does not enforce land avoidance or receiver exclusion as hard constraints during trajectory generation. Other contributions to acoustic telemetry analysis have focused on home-range estimation, residency, or summary statistics of movement \citep{total5, chap4_2, added5}, rather than on probabilistic reconstruction of continuous trajectories with quantified uncertainty.
 
 
The remainder of the paper is organized as follows. Section~\ref{sec:model} presents
our
movement model with von Mises angular noise, including the data structure, notation, and spatial constraint enforcement. Section~\ref{sec:likelihood} derives the joint likelihood for a single segment
between consecutive detections of any given fish, 
for
a complete trajectory
constituting all of the fish's consecutive segments, and
for a
multi-fish dataset. Section~\ref{sec:bayesian} develops the Bayesian formulation: 
the
prior, joint posterior, and full conditional distributions. Section~\ref{sec:mcmc} details the hybrid Gibbs--Metropolis-Hastings algorithm, covering initialization, parameter updates, trajectory imputation, and acceptance-rate tuning. 
As mentioned above, Sections~\ref{sec:oracle} and \ref{sec:realdata} present the simulation and case studies.
We conclude the paper in Section~\ref{sec:conclusion}.
Appendix~\ref{chap4_AP1} contains the derivation of the normal approximation to the von Mises angular distribution used in the likelihood computation.
\section{Model Framework with von Mises Angular Noise}\label{sec:model}
\subsection{Data Structure and Notation}\label{sec:notation}
\begin{figure}[H]
    \centering
    \includegraphics[width=0.75\columnwidth]{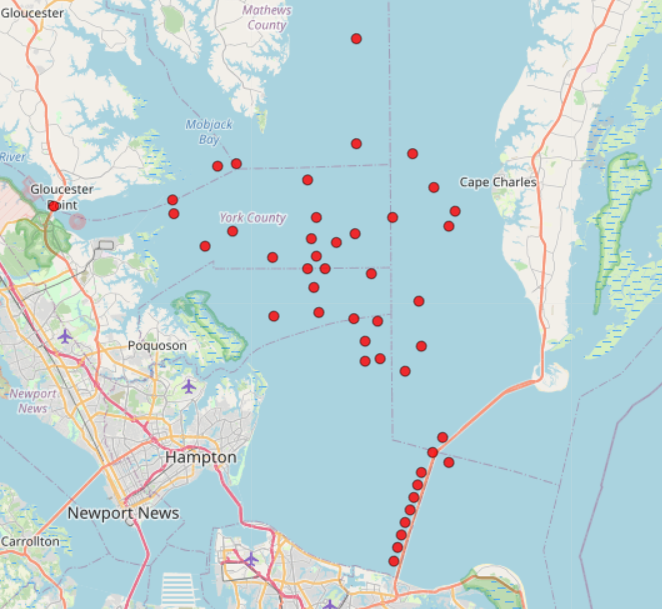}
    \caption{Locations of the $46$ acoustic receivers (red points) in the lower Chesapeake Bay used in the cobia application (Section~\ref{sec:realdata}) \citep{ahmadian2026}. Note that the receivers are positioned at sparse, irregular locations throughout the bay. Basemap \copyright~OpenStreetMap contributors.}
    \label{fig:real_array}
\end{figure}

Consider a study involving $J$ acoustically tagged fish with detections through a network of static receivers (Figure~\ref{fig:real_array}).
For fish $j$
at time steps $t = 1, 2, \ldots, T_j$
, where $j = 1, 2, \ldots, J$, 
let
$\mathbf{X}_{jt} = [X_{jt}^{(1)}, X_{jt}^{(2)}]^\top$ represent 
the bivariate location coordinate at time $t$, and $X_{jt}^{(1)}$ correspond 
to longitude and $X_{jt}^{(2)}$ to latitude.
For fish $j$, let $\tau_{N_j}$ denote the set of time steps at which the fish triggered one of the receivers in the network, and let $\tau_{M_j}$ denote the complementary set of time steps during which no receiver detected the fish. These two sets are mutually exclusive and exhaustive: $\tau_{N_j} \cap \tau_{M_j} = \emptyset$ and $\tau_{N_j} \cup \tau_{M_j} = \{1, 2, \ldots, T_j\}$. 
This partition is fundamental to our modeling approach: locations at $t \in \tau_{N_j}$ are partially informed by receiver positions and provide approximate knowledge of the fish's whereabouts, while locations at $t \in \tau_{M_j}$ must be fully imputed.
\par
The acoustic receiver network consists of $I$ spatially static receivers with known coordinates $\mathbf{R}_i = [R_i^{(1)}, R_i^{(2)}]^\top$ for $i = 1, \ldots, I$. Each receiver 
is assumed to have
a detection radius 
of
$r = 500$ meters
\citep{ahmadian2026}, 
within which tagged fish can potentially be detected. 

\begin{figure}[h]
    \centering
    \includegraphics[width=0.90\columnwidth]{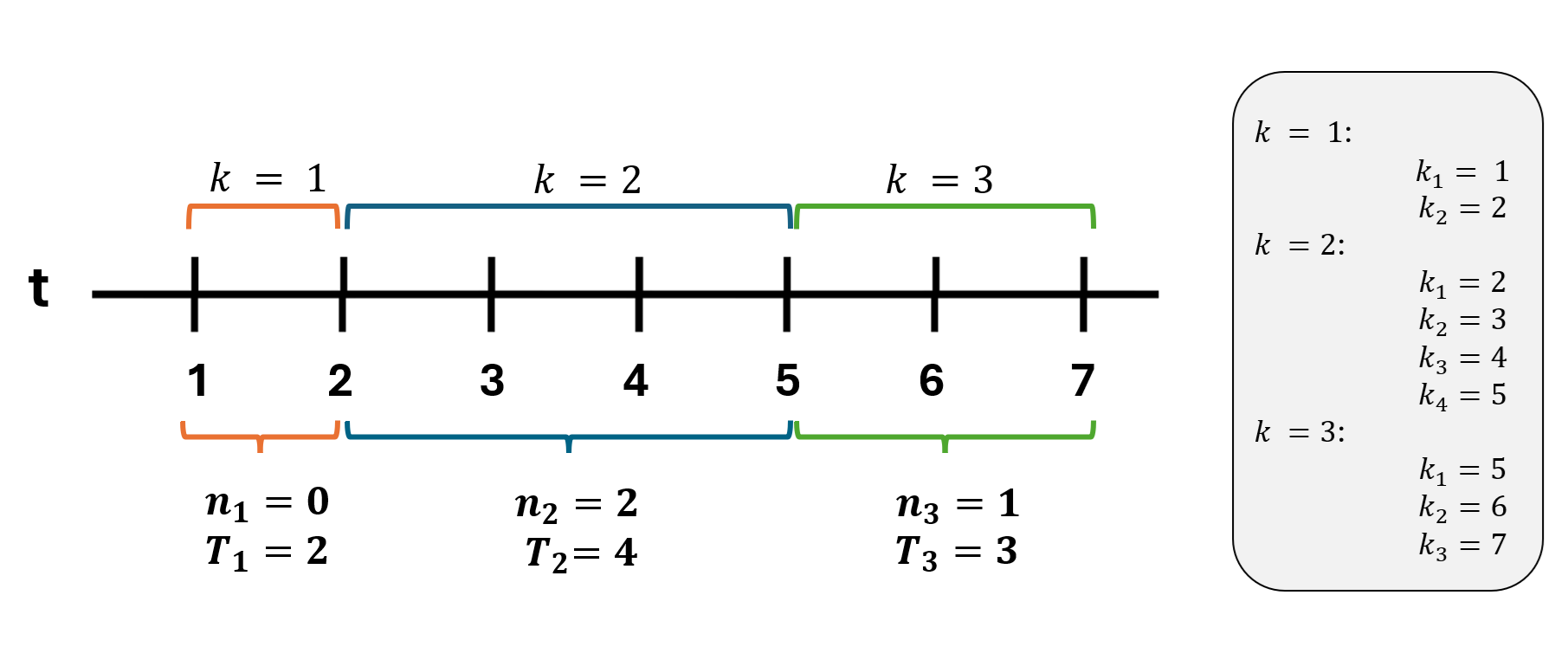}
    \caption{Illustration of the trajectory segmentation scheme for a single fish with seven time steps and three segments ($K = 3$). The timeline (top) shows segment boundaries defined by consecutive detections, with each segment $k$ spanning $T_k$ total time steps. The number of unobserved intermediate locations within each segment is $n_k = T_k - 2$: segment $k=1$ has $n_1 = 0$ unobserved steps (two consecutive detections), segment $k=2$ has $n_2 = 2$, and segment $k=3$ has $n_3 = 1$. The table (right) lists the global time indices $k_1, k_2, \ldots$ corresponding to each time step within each segment, illustrating how the segment-local index maps to the full trajectory index.}
    \label{fig:timing_expl}
\end{figure}

Each fish trajectory, which includes $|\tau_{N_j}|$ detections, decomposes into segments defined by consecutive detections. For fish $j$, let $K_j$ denote the number of segments, where segment $k$ (for $k = 1, \ldots, K_j$) connects the $k$-th detection to the $(k+1)$-th detection with $T_{jk}$ time steps including the segment's endpoints. The number of unobserved intermediate time steps within segment $k$ is $n_{jk} = T_{jk} - 2$. When referring to segment-specific locations, we denote the location of fish $j$ at time step $t$ of segment $k$ by $\mathbf{X}_{jk_t} = \mathbf{X}_{jk}^{(t)}$, with continuity requiring $\mathbf{X}_{jk}^{(1)} = \mathbf{X}_{j,k-1}^{(T_{j,k-1})}$ for $k > 1$. Nevertheless, for notational convenience, we occasionally suppress the segment index $k$. The full segmentation scheme is illustrated in Figure~\ref{fig:timing_expl}.

\subsection{Movement Model with von Mises Angular Noise}\label{sec:movement}

The movement model distinguishes between two situations: one in which the fish is detected by a receiver, and one in which its location is not available.

For time steps $t \in \tau_{N_j}$ at which fish $j$ was detected, we model the fish's true position as randomly distributed within the detection zone of the activated receiver. If receiver $i$ detected fish $j$ at time $t$, then
\begin{equation}\label{eq:detected}
\mathbf{X}_{jt} \mid \mathbf{R}_i, \sigma_R^2 \sim \mathcal{N}_2(\mathbf{R}_i, \sigma_R^2 \mathbf{I}_2),
\end{equation}
where $\sigma_R^2$ governs the spatial dispersion of the fish's location around the receiver position and $\mathbf{I}_2$ denotes the $2 \times 2$ identity matrix. As detailed in \citep{ahmadian2026}, this distributional assumption reflects the decreasing detection probability as fish move away from the receiver's center.

For the unobserved locations, we employ a movement model that combines stochastic distance and direction components, reflecting the ecological understanding that fish often exhibit goal-directed behavior between detections \citep{Dingle2007}. Consider a single segment, say $k$, of fish $j$'s trajectory, with the fish located at $\mathbf{X}_{j,(t-1)}$ at time $t-1$ and moving toward destination $\mathbf{X}_j^* = \mathbf{X}_{j,T_{jk}}$ (both segment endpoints are imputed via equation~\eqref{eq:detected}). The fish's location at time $t$ is modeled as
\begin{equation}
\mathbf{X}_{jt} = \mathbf{X}_{j,(t-1)} + \begin{bmatrix}
|D_{jt}| \cos(\theta_{jt} + \psi_{jt}) \\
|D_{jt}| \sin(\theta_{jt} + \psi_{jt})
\end{bmatrix},
\end{equation}
where $\theta_{jt}$ is the direction from $\mathbf{X}_{j,(t-1)}$ to the final destination $\mathbf{X}^*_j$, and the movement increment has two stochastic elements: a distance term $D_{jt}$ and an angular deviation $\psi_{jt}$.

The distance element $D_{jt}$ represents the size of fish displacement at time $t$:
\begin{equation}\label{eq:distance}
D_{jt} \mid d_{jt}, \phi \sim \mathcal{N}\left(\frac{d_{jt}}{T_{jk} - (t-1)}, \; d_{jt}^{\phi}\right),
\end{equation}
where $d_{jt} = \|\mathbf{X}_j^* - \mathbf{X}_{j,(t-1)}\|$ is the remaining distance from $\mathbf{X}_{j,(t-1)}$ to the destination $\mathbf{X}_j^*$. The mean represents the average step size needed to cover the remaining distance in equal increments over the remaining time steps. The variance, controlled by the parameter $\phi > 0$, allows variability in step sizes that grows with remaining distance and tightens near the destination.

The directional element combines a deterministic direction toward the segment's destination with a stochastic angular deviation. The angle from the current location $\mathbf{X}_{j,(t-1)}$ to the destination $\mathbf{X}_j^*$ is
\begin{equation}
\theta_{jt} = \operatorname{atan2}\!\left(X_j^{*(2)} - X_{j,(t-1)}^{(2)}, \; X_j^{*(1)} - X_{j,(t-1)}^{(1)}\right).
\end{equation}
In contrast to \citep{ahmadian2026}, where 
angular noise
follows a normal distribution, 
we now 
replace it with
the von Mises distribution. Angular data are inherently circular and the normal distribution fails to respect this topology. The von Mises distribution is the analog of the normal distribution on the circle \citep{chap4ref1}, with density
\begin{equation}
f(\psi \mid \mu, \kappa) = \frac{1}{2\pi I_0(\kappa)} \exp\{\kappa \cos (\psi - \mu)\},
\end{equation}
where $I_n(\kappa)$ is the modified Bessel function of order $n$:
\begin{equation}\label{eq:bessel}
I_n(\kappa) = \frac{1}{2\pi} \int_0^{2\pi} \exp \{\kappa \cos \theta\} \cos (n \theta) \, d\theta,
\end{equation}
and the concentration parameter $\kappa \geq 0$ controls the dispersion around the mean angle $\mu$. We take $\mu = 0$, corresponding to no preferred change of direction. The angular noise is therefore modeled as
\begin{equation}\label{eq:vonmises}
\psi_{jt} \mid \kappa_{jt} \sim \text{vonMises}(0, \kappa_{jt}).
\end{equation}

The concentration parameter $\kappa$ operates as a precision parameter: as $\kappa \to 0$, the von Mises distribution converges to the uniform distribution on the circle, representing complete directional uncertainty; as $\kappa \to \infty$, the distribution concentrates all mass at the mean angle. For moderate to large $\kappa$, the von Mises distribution is well-approximated by a wrapped normal distribution with variance $\sigma^2 \approx 1/\kappa$. Small $\kappa$ (e.g., $\kappa = 0.5$) produces a nearly flat density and large directional uncertainty, while large $\kappa$ produces sharply peaked densities corresponding to highly directed movement.

The concentration parameter $\kappa_{jt}$ is modeled to capture behavioral differences between short and long temporal gaps between detections:
\begin{equation}\label{eq:kappa}
\kappa_{jt} = \begin{cases}
\displaystyle\frac{1}{\gamma \cdot \exp\{n_{j}-(t-1)\}} & \text{if } n_j \leq \beta, \\[12pt]
\displaystyle\frac{1}{\gamma \cdot U_{jt}} & \text{if } n_j > \beta,
\end{cases}
\end{equation}
where $n_{j} = T_{j} - 2$ is the gap length (number of unobserved time steps in the segment), $\gamma > 0$ is a baseline concentration parameter, $\beta \in \mathbb{N}^{+}$ is a behavioral threshold, and $U_{jt} \sim \text{Uniform}(0, \beta)$.

Equation~\eqref{eq:kappa} produces ecologically interpretable behavior. When the number of undetected time steps is small ($n_j \leq \beta$): early in the segment imputation ($t$ small), the quantity $n_j - (t-1)$ is large, producing a small concentration parameter $\kappa_{jt}$. The resulting diffuse von Mises distribution allows the fish freedom to deviate from the direct path. As imputation progresses and $t$ increases, the exponent decreases toward zero, the denominator shrinks, and $\kappa_{jt}$ grows: the fish travels more directly toward the segment's endpoint. For segments with many undetected time steps ($n_j > \beta$), we lack information to impose temporal structure on directional behavior. Drawing $U_{jt}$ independently from a uniform distribution at each time step produces concentration values that span the full range of plausible behaviors, acknowledging that during long gaps the fish may wander, move directly, or alternate between these patterns. The threshold $\beta$ thus serves as a behavioral switch point.

\subsection{Spatial Constraints}\label{sec:constraints}

To ensure biological realism and consistency with observed data, two categories of constraints are enforced: the impossibility of terrestrial movement, and the requirement that undetected fish remain outside all unactivated receiver detection zones.

\textbf{Land-barrier constraint.} Each imputed location $\mathbf{X}_{jt}$ must lie within aquatic regions, preventing placement on land. Let $\mathcal{W} \subset \mathbb{R}^2$ denote the set of all water locations in the study domain. Then for every fish $j$ and time step $t$,
\[
\mathbf{X}_{jt} \in \mathcal{W}.
\]

\textbf{Receiver-exclusion constraint.} For all unobserved time steps $t \in \tau_{M_j}$, the imputed location must remain outside the detection radius of any inactivated receiver. Formally, for all $t \in \tau_{M_j}$ and all $i = 1, \ldots, I$,
\[
\|\mathbf{X}_{jt} - \mathbf{R}_i\| > r.
\]
This ensures imputed trajectories are consistent with the absence of detections at those time steps.

Two strategies exist for enforcing these constraints: point-based rejection, which resamples individual locations that violate a constraint while holding the rest of the segment fixed, and segment-based rejection, which discards and regenerates the entire segment upon any violation. Instead of the point-based rejection strategy used in \citep{ahmadian2026}, we adopt a segment-based strategy: if any proposed location within a segment violates either constraint, the entire segment is regenerated from its starting point through to its endpoint. This ensures that every accepted segment represents a complete and ecologically plausible realization of the fish's movement, and avoids the geometric inconsistencies that can arise with point-based rejection in constrained regions, where correcting one violation may introduce new ones nearby.

\section{Likelihood}\label{sec:likelihood}

Following \citep{ahmadian2026}, we derive the likelihood as a product of conditional densities, first for a single trajectory segment of one fish, then for a complete multi-segment trajectory of one fish, and finally for the full multi-fish dataset. For a single segment from $t = 1$ to $t = T_j$, dropping the fish index $j$ for notational simplicity, the likelihood contribution from the two detected endpoints is
\begin{equation*}
\mathcal{P}_0(\mathbf{X}_1, \mathbf{X}_T \mid \mathbf{R}_1, \mathbf{R}_T, \sigma_R^2) = \left( \frac{1}{2\pi \sigma_R^{2}} \right)^2 \exp\left( -\frac{1}{2\sigma_{R}^2} \sum_{t=1,T}\left[(\mathbf{X}_t^{(1)} - \mathbf{R}_{t}^{(1)})^2 + (\mathbf{X}_t^{(2)} - \mathbf{R}_{t}^{(2)})^2 \right] \right).
\end{equation*}

Defining
$\mathbf{Z}_{t} = [\cos(\theta_t + \psi_t),\; \sin(\theta_t + \psi_t)]^\top$
with $\psi_t \sim \text{vonMises}(0, \kappa_t)$, the marginal moments of $\mathbf{Z}_t$ are
\begin{equation} \label{eq:Exp_z}
\mathbb{E}(\mathbf{Z}_{t} \mid \theta_{t}, \kappa_{t}) =
\begin{bmatrix}
\cos(\theta_{t}) \, \frac{I_{1}(\kappa_{t})}{I_{0}(\kappa_{t})} \\
\sin(\theta_{t}) \, \frac{I_{1}(\kappa_{t})}{I_{0}(\kappa_{t})}
\end{bmatrix},
\end{equation}
and the covariance matrix is
\begin{equation} \label{eq:Var_z}
\text{Var}(\mathbf{Z}_{t} \mid \theta_{t}, \kappa_{t}) =
\begin{bmatrix}
\sigma_{t, 1} & \sigma_{t, 2} \\
\sigma_{t, 3} & \sigma_{t, 4}
\end{bmatrix},
\end{equation}
where
\begin{align*}
\sigma_{t, 1} &= \tfrac{1}{2} \left[1 + \cos(2\theta_{t}) \, \frac{I_{2}(\kappa_{t})}{I_{0}(\kappa_{t})} - 2 \cos^{2}(\theta_{t}) \left(\frac{I_1(\kappa_{t})}{I_{0}(\kappa_{t})}\right)^{2} \right], \\
\sigma_{t, 4} &= \tfrac{1}{2} \left[1 - \cos(2\theta_{t}) \, \frac{I_{2}(\kappa_{t})}{I_{0}(\kappa_{t})} - 2 \sin^{2}(\theta_{t}) \left(\frac{I_{1}(\kappa_{t})}{I_{0}(\kappa_{t})}\right)^{2} \right], \\
\sigma_{t, 2} &= \sigma_{t, 3} = \sin(\theta_{t}) \cos(\theta_{t}) \left[ \frac{I_{2}(\kappa_{t})}{I_{0}(\kappa_{t})} - \left(\frac{I_{1}(\kappa_{t})}{I_{0}(\kappa_{t})}\right)^{2} \right].
\end{align*}
Derivations of these moments appear in Appendix~\ref{chap4_AP1}. For moderate to large $\kappa_t$ (specifically, $\kappa_t > 10$; see \citep{chap4ref1}), we use the normal approximation
\begin{equation}\label{eq:vmnormal}
\mathbf{Z}_t \approx \mathcal{N}_2(\boldsymbol{\mu}_z, \boldsymbol{\Sigma}_z),
\end{equation}
where $\boldsymbol{\mu}_z = \mathbb{E}(\mathbf{Z}_t \mid \theta_t, \kappa_t)$ and $\boldsymbol{\Sigma}_z = \text{Var}(\mathbf{Z}_t \mid \theta_t, \kappa_t)$ with entries from~\eqref{eq:Exp_z} and~\eqref{eq:Var_z}.
This approximation is justified for $\kappa_t > 10$ because the von Mises distribution is well-approximated by a normal distribution \citep{chap4ref1}.
Setting $\mathbf{W}_t = |D_t|\mathbf{Z}_t$, we have
\[
\mathbf{W}_t \mid D_t, \theta_t, \kappa_t \approx \mathcal{N}_2\!\left(|D_t| \boldsymbol{\mu}_z, \; D_t^2 \boldsymbol{\Sigma}_z\right),
\]
and since $\mathbf{X}_t = \mathbf{X}_{t-1} + \mathbf{W}_t$,
\[
\mathbf{X}_t \mid \mathbf{X}_{t-1}, D_t, \theta_t, \kappa_t \approx \mathcal{N}_2\!\left(\mathbf{X}_{t-1} + |D_t| \boldsymbol{\mu}_z, \; D_t^2 \boldsymbol{\Sigma}_z\right)
\]
with density
\begin{align*}
\mathcal{P}_{1}(\mathbf{X}_t \mid \mathbf{X}_{t-1}, D_t, \theta_t, \kappa_t) =\;& \frac{1}{2\pi D_t^2 |\boldsymbol{\Sigma}_z|^{1/2}} \\
& \times \exp\!\left\{-\tfrac{1}{2} (\mathbf{X}_t - \mathbf{X}_{t-1} - |D_t| \boldsymbol{\mu}_z)^\top (D_t^2 \boldsymbol{\Sigma}_z)^{-1} (\mathbf{X}_t - \mathbf{X}_{t-1} - |D_t| \boldsymbol{\mu}_z) \right\}.
\end{align*}

The distance component has density
\begin{equation*}
\mathcal{P}_2(D_t \mid d_t, \phi) = \frac{1}{\sqrt{2 \pi d_{t}^{\phi}}} \exp\!\left\{-\frac{1}{2 d_{t}^{\phi}} \left(D_t - \frac{d_{t}}{T - (t-1)}\right)^2\right\}.
\end{equation*}

For a single trajectory segment from $t = 1$ to $t = T$:
\begin{equation}\label{eq:lik_oneseg}
\mathcal{L}(\mathbf{X}, \mathbf{D}, \boldsymbol{\theta}, \mathbf{d} \mid \boldsymbol{\Omega}, \mathbf{R}) = \mathcal{P}_0(\mathbf{X}_1, \mathbf{X}_T \mid \mathbf{R}_1, \mathbf{R}_T, \sigma_R^2) \prod_{t=2}^{T-1} \mathcal{P}_1(\mathbf{X}_t \mid \mathbf{X}_{t-1}, D_t, \theta_t, \kappa_t) \, \mathcal{P}_2(D_t \mid d_t, \phi),
\end{equation}
where $\boldsymbol{\Omega} = \{\sigma_R^2, \phi, \gamma, \beta\}$ is the complete parameter set. For a complete trajectory of one fish comprising $K$ segments,
\begin{align}\label{eq:lik_fulltraj}
\mathcal{L}(\mathbf{X}^k, \mathbf{D}^k, \boldsymbol{\theta}^k, \mathbf{d}^k \mid \boldsymbol{\Omega}, \mathbf{R}) =\;& \prod_{k=1}^{K} \biggl\{ \mathcal{P}_0(\mathbf{X}_{k_1}, \mathbf{X}^*_k \mid \mathbf{R}_{k_1}, \mathbf{R}_{k_{T_k}}, \sigma_R^2) \notag \\
& \prod_{t=2}^{T_k-1} \mathcal{P}_1(\mathbf{X}_{k_t} \mid \mathbf{X}_{k_{t-1}}, D_{k_t}, \theta_{k_t}, \kappa_{k_t}) \, \mathcal{P}_2(D_{k_t} \mid d_{k_t}, \phi) \biggr\}.
\end{align}
Assuming conditional independence across individuals given the shared parameter vector $\boldsymbol{\Omega}$, the complete likelihood for a study with $J$ tagged fish is
\begin{align}\label{eq:lik_allfish}
\mathcal{L}(\{\mathbf{X}_j, \mathbf{D}_j, \boldsymbol{\theta}_j, \mathbf{d}_j\}_{j=1}^{J} \mid \boldsymbol{\Omega}, \mathbf{R}) =\;& \prod_{j=1}^{J} \prod_{k=1}^{K_j} \biggl\{ \mathcal{P}_0(\mathbf{X}_{jk_1}, \mathbf{X}^*_{jk} \mid \mathbf{R}_{jk_1}, \mathbf{R}_{jk_{T_{jk}}}, \sigma_R^2) \notag \\
& \prod_{t=2}^{T_{jk}-1} \mathcal{P}_1(\mathbf{X}_{jk_t} \mid \mathbf{X}_{jk_{t-1}}, D_{jk_t}, \theta_{jk_t}, \kappa_{jk_t}) \, \mathcal{P}_2(D_{jk_t} \mid d_{jk_t}, \phi) \biggr\}.
\end{align}

\section{Bayesian Framework}\label{sec:bayesian}

Building on the movement model and likelihood developed in the previous sections, we now implement Bayesian inference using Markov chain Monte Carlo (MCMC) methods to sample from the joint posterior distribution of model parameters given the observed acoustic detection data. The Bayesian framework provides a principled mechanism for incorporating prior knowledge and quantifying parameter uncertainty through posterior distributions.

\subsection{Prior Specification}\label{sec:priors}

We specify priors that balance ecological realism with computational tractability, exploiting conjugacy where convenient:
\begin{align*}
\sigma_R^2 &\sim \text{Inv-Gamma}(a_R, b_R), \\
\log(\phi) &\sim \mathcal{N}(\mu_\phi, \sigma_\phi^2), \\
\log(\gamma) &\sim \mathcal{N}(\mu_\gamma, \sigma_\gamma^2), \\
\beta &\sim \text{Poisson}(\lambda_\beta).
\end{align*}
The inverse-gamma prior on $\sigma_R^2$ is conjugate to the normal likelihood for detected locations and enables direct Gibbs sampling. The log-normal priors on $\phi > 0$ and $\gamma > 0$ enforce positivity, as justified through prior predictive simulation in \citep{ahmadian2026}. The Poisson prior on $\beta \in \mathbb{N}^+$ accommodates its discrete, non-negative nature while placing most mass on small values consistent with short temporal gaps.

\subsection{Joint Posterior Distribution}\label{sec:post_joint}

For a single fish with a single segment with unobserved time steps $\tau_M = \{2, 3, \ldots, T-1\}$ and observed endpoints at $\tau_N = \{1, T\}$, the complete data for the segment includes the locations $\mathbf{X} = \{\mathbf{X}_1, \mathbf{X}_2, \ldots, \mathbf{X}_{T-1}, \mathbf{X}^*\}$, where $\mathbf{X}^* = \mathbf{X}_T$ is the endpoint location, together with the latent movement variables $\mathbf{D} = \{D_2, \ldots, D_{T-1}\}$, angles $\boldsymbol{\theta} = \{\theta_2, \ldots, \theta_{T-1}\}$, and remaining distances $\mathbf{d} = \{d_2, \ldots, d_{T-1}\}$. By Bayes' theorem, the joint posterior distribution for this segment is
\begin{equation}\label{eq:post_oneseg}
\pi(\boldsymbol{\Omega} \mid \mathbf{X}, \mathbf{D}, \boldsymbol{\theta}, \mathbf{d}, \mathbf{R}) \propto \mathcal{L}(\mathbf{X}, \mathbf{D}, \boldsymbol{\theta}, \mathbf{d} \mid \boldsymbol{\Omega}, \mathbf{R}) \, \pi(\boldsymbol{\Omega}),
\end{equation}
where $\mathcal{L}(\cdot)$ is the segment likelihood from equation~\eqref{eq:lik_oneseg}, and the prior factorizes under prior independence:
\[
\pi(\boldsymbol{\Omega}) = \pi(\sigma_R^2) \, \pi(\phi) \, \pi(\gamma) \, \pi(\beta).
\]

For a single fish trajectory comprising $K$ segments, we extend equation~\eqref{eq:post_oneseg} to incorporate all segments. Let $\mathbf{X}^k = \{\mathbf{X}_{k_1}, \mathbf{X}_{k_2}, \ldots, \mathbf{X}_{k_{T_k-1}}, \mathbf{X}^{*}_k\}$ denote the locations in segment $k$, and let $\mathbf{D}^k$, $\boldsymbol{\theta}^k$, $\mathbf{d}^k$ represent the corresponding latent variables. The joint posterior for one fish is
\begin{equation}\label{eq:post_onefish}
\pi(\boldsymbol{\Omega} \mid \{\mathbf{X}^k, \mathbf{D}^k, \boldsymbol{\theta}^k, \mathbf{d}^k\}_{k=1}^{K}, \mathbf{R}) \propto \mathcal{L}(\{\mathbf{X}^k, \mathbf{D}^k, \boldsymbol{\theta}^k, \mathbf{d}^k\}_{k=1}^{K} \mid \boldsymbol{\Omega}, \mathbf{R}) \, \pi(\boldsymbol{\Omega}),
\end{equation}
with likelihood given by~\eqref{eq:lik_fulltraj}. The joint posterior for all $J$ fish is
\begin{equation}\label{eq:post_allfish}
\pi(\boldsymbol{\Omega} \mid \{\mathbf{X}_j, \mathbf{D}_j, \boldsymbol{\theta}_j, \mathbf{d}_j\}_{j=1}^{J}, \mathbf{R}) \propto \left[\prod_{j=1}^{J} \mathcal{L}_j(\mathbf{X}_j, \mathbf{D}_j, \boldsymbol{\theta}_j, \mathbf{d}_j \mid \boldsymbol{\Omega}, \mathbf{R})\right] \pi(\boldsymbol{\Omega}),
\end{equation}
where $\mathcal{L}_j$ denotes the likelihood contribution from fish $j$.

\subsection{Full Conditional Distributions}\label{sec:fullcond}
Among the four model parameters, $\sigma_R^2$ is the only one with a closed-form full conditional distribution due to conjugacy between the inverse-gamma prior and the normal likelihood for detected locations (Equation~\eqref{eq:detected}).
Given the imputed locations at detected time steps $\{\mathbf{X}_{jt} : t \in \tau_{N_j}\}$ for all fish $j = 1, \ldots, J$, the full conditional is:
\begin{equation}
\sigma_R^{2} \mid \mathbf{X}, \mathbf{R}, \phi, \gamma, \beta \sim \text{Inv-Gamma}(a^*_R, b^*_R),
\end{equation}
where
\begin{equation}
a^*_R = a_R + \sum_{j=1}^{J} |\tau_{N_{j}}|, \qquad
b_R^* = b_R + \frac{1}{2} \sum_{j=1}^{J} \sum_{t \in \tau_{N_{j}}} 
\|\mathbf{X}_{jt} - \mathbf{R}_{{jt}}\|^2.
\end{equation}
Here, $|\tau_{N_j}|$ denotes the number of detection events for fish $j$, $\mathbf{R}_{{jt}}$ is the receiver that detected fish $j$ at time $t$, and $\|\cdot\|$ denotes distance.
The full conditionals for $\phi$, $\gamma$, and $\beta$ do not have a standard form, as their priors are not conjugate to the likelihood and require a Metropolis-Hastings (MH) sampling.
The full conditional for $\phi$ is:
\begin{equation}
\pi(\phi \mid \mathbf{X}, D, d, \sigma_R^2, \gamma, \beta) \propto 
\left[\prod_{j=1}^{J} \prod_{k=1}^{K_j} \prod_{t=2}^{T_{jk}-1} 
\mathcal{P}_2(D_{jk_t} \mid d_{jk_t}, \phi)\right] \pi(\phi),
\end{equation}
where $\mathcal{P}_2(D \mid d, \phi)$ is the normal density for step distance with variance $d^{\phi}$. This expands to:
\begin{equation}
\pi(\phi \mid \cdot) \propto \prod_{j,k,t} \left(d_{jk_t}^{\phi}\right)^{-1/2} \exp \Biggl\{-\frac{1}{2d_{jk_t}^{\phi}}\left(D_{jk_t} - \frac{d_{jk_t}}{T_{jk}-(t-1)}\right)^2 \Biggl\} \cdot \frac{1}{\phi} \exp\Biggl\{-\frac{(\log\phi - \mu_\phi)^2}{2\sigma_\phi^2}\Biggl\},
\end{equation}
which requires MH sampling.
%
%
The full conditional for $\gamma$ is:
\begin{equation}
\pi(\gamma \mid \mathbf{X}, D, \theta, \sigma_R^2, \phi, \beta) \propto \left[\prod_{j=1}^{J} \prod_{k=1}^{K_j} \prod_{t=2}^{T_{jk}-1} \mathcal{P}_1(\mathbf{X}_{jk_t} \mid \mathbf{X}_{jk_{t-1}}, D_{jk_t}, \theta_{jk_t}, \kappa_{jk_t})\right] \pi(\gamma),
\end{equation}
which also lacks a standard form and requires MH sampling.
%
%
The full conditional for $\beta$ is:
\begin{equation}
\pi(\beta \mid \mathbf{X}, D, \theta, \sigma_R^2, \phi, \gamma) \propto \left[\prod_{j=1}^{J} \prod_{k=1}^{K_j} \prod_{t=2}^{T_{jk}-1} \mathcal{P}_1(\mathbf{X}_{jk_t} \mid \mathbf{X}_{jk_{t-1}}, D_{jk_t}, \theta_{jk_t}, \kappa_{jk_t})\right] \pi(\beta),
\end{equation}
and it not only requires MH sampling but is also a discrete parameter; thus, we use a discrete proposal distribution in the MH algorithm.
%

The structure of the full conditionals distributions suggests a hybrid MCMC approach. The conjugacy of $\sigma_R^2$ enables efficient Gibbs sampling, while the remaining parameters $(\phi, \gamma, \beta)$ require Metropolis-Hastings updates. Furthermore, because the likelihood depends on the complete trajectory, which itself depends on parameter values, parameter updates must be integrated with trajectory imputation.
This hybrid Gibbs-Metropolis-Hastings algorithm, along with strategies for proposal distributions and trajectory imputation, is developed in detail in the next section.
\section{Hybrid Gibbs--Metropolis-Hastings Algorithm}\label{sec:mcmc}

\subsection{Algorithm Overview}

The algorithm combines Gibbs sampling and Metropolis-Hastings updates and alternates between two phases: parameter updates and trajectory imputation. This alternating scheme enables efficient exploration of the joint posterior $\pi(\boldsymbol{\Omega}, \{\mathbf{X}_j, \mathbf{D}_j, \boldsymbol{\theta}_j, \mathbf{d}_j\}_{j=1}^{J} \mid \mathbf{R})$ even though the complete conditionals for trajectories cannot be expressed in closed form \citep{total5, chap4_2, added5}. After a burn-in period and sufficient iterations, the Markov chain generates samples that approximate the target posterior distribution, enabling Bayesian inference on both trajectory reconstruction and model parameters.

\subsection{Initialization}

We specify initial values $\boldsymbol{\Omega}^{(0)} = (\sigma_R^{2(0)}, \phi^{(0)}, \gamma^{(0)}, \beta^{(0)})$ chosen to produce valid initial trajectories that satisfy spatial constraints. For $\sigma_R^{2(0)}$ we set $\sigma_R^{2(0)} = 2.19 \times 10^{-6}$, corresponding to $\sigma_R^{(0)} \approx r/3$, where $r = 500\;\text{m} \approx 0.0045^{\circ}$ is the detection radius. This $3\sigma_R \approx r$ rule ensures that approximately $99\%$ of fish locations at detected positions fall within the receiver detection zone. For the remaining parameters we set $\phi^{(0)} = 2$, $\gamma^{(0)} = 0.1$, and $\beta^{(0)} = 5$; these values were validated through prior predictive simulation in \citep{ahmadian2026}. The algorithm then generates initial trajectories $\{\mathbf{X}_j^{(0)}, \mathbf{D}^{(0)}_j, \boldsymbol{\theta}^{(0)}_j, \mathbf{d}^{(0)}_j\}_{j=1}^{J}$ and computes the initial likelihood $\mathcal{L}^{(0)}$.

\subsection{Parameter Updates (Phase 1)}

Given the trajectories from iteration $m-1$, we update each parameter while holding the trajectory fixed.

\subsubsection*{Gibbs update for $\sigma_R^2$}

We draw $\sigma_R^2$ directly from its full conditional. The posterior hyperparameters are
\begin{equation*}
a^*_R = a_R + \sum_{j=1}^{J} |\tau_{N_j}|, \qquad
b_R^{*(m)} = b_R + \frac{1}{2} \sum_{j=1}^{J} \sum_{t \in \tau_{N_j}} \|\mathbf{X}^{(m-1)}_{jt} - \mathbf{R}_{jt}\|^2,
\end{equation*}
and we sample
\[
\sigma_R^{2(m)} \sim \text{Inv-Gamma}(a_R^*, b_R^{*(m)}).
\]
This step is efficient: a single draw from the inverse-gamma distribution with no acceptance step required.

\subsubsection*{Metropolis-Hastings updates for $\phi$, $\gamma$, $\beta$}

The three movement parameters are updated sequentially using individual MH steps, all evaluated against the same fixed trajectory from iteration $m-1$.

\textbf{Proposals for $\phi$ and $\gamma$.} Since both must remain positive, we use log-normal random walks:
\begin{align*}
\log(\phi^{*}) &\sim \log(\phi^{(m-1)}) + \mathcal{N}(0, \sigma_{\phi_p}^2), \\
\log(\gamma^{*}) &\sim \log(\gamma^{(m-1)}) + \mathcal{N}(0, \sigma_{\gamma_p}^2),
\end{align*}
where $\sigma_{\phi_p}^2$ and $\sigma_{\gamma_p}^2$ are proposal variances tuned to achieve target acceptance rates.

\textbf{Proposal for $\beta$.} Because $\beta$ is integer-valued, we use a discrete uniform random walk:
\begin{equation}
\beta^{*} = \beta^{(m-1)} + \Delta, \qquad \Delta \sim \text{DU}\{-s, -s+1, \ldots, s\},
\end{equation}
where $\text{DU}$ denotes the discrete uniform distribution. Any proposal $\beta^{*} \leq 0$ is automatically rejected (the chain remains at $\beta^{(m-1)}$). Because the proposal is symmetric, the MH acceptance ratio simplifies by eliminating the proposal density terms.

During Phase 1, all parameter updates evaluate the likelihood under the same fixed trajectory but under different parameter proposals. This is the data-augmentation interpretation of the algorithm: ``Given that the fish took this specific trajectory, which parameter values make the observations more likely?''

\subsubsection*{Acceptance criterion}

For each parameter, we determine acceptance using the standard Metropolis-Hastings criterion. We describe the acceptance probability for a generic parameter $\xi \in \{\phi, \gamma, \beta\}$.
Let $\mathcal{L}^{(m-1)}$ denote the likelihood under parameters at iteration $m-1$ with the fixed trajectory $\{\mathbf{X}_j^{(m-1)}, \textbf{D}_j^{(m-1)},$ $ \boldsymbol{\theta}_j^{(m-1)}, \textbf{d}_j^{(m-1)}\}_{j=1}^{J}$, and $\mathcal{L}^*$ denote the likelihood under the proposed parameter with that trajectory, both computed via Equation~\eqref{eq:lik_allfish}.

For $\phi$ and $\gamma$ (log-normal proposals), the acceptance probability is:
\begin{equation}\label{chap4_eq_acceptance_phi_gamma}
\alpha = \min\left(1, \frac{\mathcal{L}^{*} \cdot \pi(\xi^*)}{\mathcal{L}^{(m-1)} \cdot \pi(\xi^{(m-1)})} \cdot \frac{\xi^*}{\xi^{(m-1)}}\right),
\end{equation}
where the ratio $\xi^* / \xi^{(m-1)}$ is the Jacobian adjustment for the log-normal transformation \citep{chap4_1}.
Because the proposal for $\phi$ and $\gamma$ is performed on the log-scale ($\log \xi^* \sim \mathcal{N}$), but the prior and likelihood are evaluated on the natural scale, a Jacobian adjustment factor is required. The acceptance ratio includes the term $\xi^* / \xi^{(m-1)}$ to account for the non-linear transformation between the proposal space and the parameter space, ensuring the chain converges to the correct target distribution.

For $\beta$ (symmetric discrete proposal), the acceptance probability simplifies to:
\begin{equation}\label{chap4_eq_acceptance_beta}
\alpha = \min\left(1, \frac{\mathcal{L}^{*} \cdot \pi(\beta^*)}{\mathcal{L}^{(m-1)} \cdot \pi(\beta^{(m-1)})}\right),
\end{equation}
with no Jacobian term because the discrete uniform proposal is symmetric.
In practice, we work with log-probabilities to avoid numerical underflow from very small likelihood values:
\begin{equation}
\log \alpha = \min \left( 0, \left[\log \mathcal{L}^{*} + \log \pi(\xi^*)\right] - \left[\log \mathcal{L}^{(m-1)} + \log \pi(\xi^{(m-1)})\right] + \log J \right),
\end{equation}
where $\log J = \log(\xi^*) - \log(\xi^{(m-1)})$ for $\phi$ and $\gamma$, and $\log J = 0$ for $\beta$.
We accept the proposal if $\log U < \log \alpha$, where $U \sim \text{Uniform}(0,1)$. Upon acceptance, we set $\xi^{(m)} = \xi^*$ and update the current likelihood $\mathcal{L}^{(m)} = \mathcal{L}^*$ to incorporate $\xi^*$. Upon rejection, we retain $\xi^{(m)} = \xi^{(m-1)}$ and $\mathcal{L}^{(m)} = \mathcal{L}^{(m-1)}$. This process repeats for each of the three movement parameters $\xi \in \{\phi, \gamma, \beta \}$ in sequence. When the sequence is complete, the last updated $\mathcal{L}^{(m)}$ is the final $\mathcal{L}^{(m)}$ for iteration $m$.

\subsection{Trajectory Imputation (Phase 2)}

After all parameter updates are complete, we generate new trajectories for all 
fish using the updated parameter vector $\boldsymbol{\Omega}^{(m)} = (\sigma_R^{2(m)}, \phi^{(m)}, \gamma^{(m)}, \beta^{(m)})$. 
Trajectory generation proceeds using the movement model described in Section~\ref{sec:movement}, with spatial constraints enforced through rejection sampling as detailed in Section~\ref{sec:constraints}. After generating the new trajectories, we recompute the likelihood $\mathcal{L}^{(m)}$ using these new trajectories with the updated parameters. These new trajectories $\{\mathbf{X}_j^{(m)}, \textbf{D}_j^{(m)},$ $ \boldsymbol{\theta}_j^{(m)}, \textbf{d}_j^{(m)}\}_{j=1}^{J}$ will then be used as the fixed trajectory for all parameter updates in iteration $m+1$.

\subsection{Algorithm Summary and Acceptance Rates}

Algorithm~\ref{alg:general_hybrid} summarizes the procedure. The algorithm uses Gibbs sampling for $\sigma_R^2$ due to conjugacy, and individual Metropolis-Hastings updates for $\phi$, $\gamma$, and $\beta$. Each parameter is updated separately with its own proposal distribution and acceptance decision. Trajectory regeneration occurs only once per iteration in Phase 2, after all parameters have been updated.
The key algorithmic feature is that parameter updates (Phase 1) all use the same trajectory when computing acceptance ratios, asking how likely the different parameter values are, given a fixed trajectory. Subsequently, the trajectory update (Phase 2) incorporates the new parameter values by generating a completely new trajectory. This alternating scheme efficiently explores the joint posterior of parameters and latent trajectories.
Algorithm \ref{alg:general_hybrid} summarizes the hybrid Gibbs-Metropolis-Hastings structure for $N_{\text{iter}}$ iterations.

\begin{algorithm}[H]
\caption{Hybrid Gibbs-Metropolis-Hastings Algorithm for Multi-Fish Model Inference}
\label{alg:general_hybrid}
\small
\begin{algorithmic}
\STATE \textbf{Input:} Fish data $\{(\mathbf{X}_j, \tau_{N_j})\}_{j=1}^{J}$, receiver coordinates $\mathbf{R}$, prior hyperparameters, proposal variances, number of iterations $N_{\text{iter}}$
\STATE \textbf{Initialize:} $\boldsymbol{\Omega}^{(0)} = (\sigma_R^{2(0)}, \phi^{(0)}, \gamma^{(0)}, \beta^{(0)})$
\STATE Generate initial trajectories $\{\mathbf{X}_j^{(0)}, \textbf{D}_j^{(0)}, \boldsymbol{\theta}_j^{(0)}, \textbf{d}_j^{(0)}\}_{j=1}^{J}$ using $\boldsymbol{\Omega}^{(0)}$
\STATE Compute initial likelihood $\mathcal{L}^{(0)}$ using initial trajectories and parameters
\STATE
\FOR{$m = 1$ to $N_{\text{iter}}$}
    \STATE
    \STATE \textbf{Phase 1: Parameter Updates (using fixed trajectory from iteration $m-1$)}
    \STATE
    \STATE \textbf{Step 1: Gibbs Update for $\sigma_R^2$}
    \STATE \quad Compute posterior hyperparameters $a_R^*$, $b_R^{*^{(m)}}$ from fixed trajectories $\{\mathbf{X}_j^{(m-1)}, \textbf{D}_j^{(m-1)}, \boldsymbol{\theta}_j^{(m-1)}, \textbf{d}_j^{(m-1)}\}_{j=1}^{J}$
    \STATE \quad Sample $\sigma_R^{2(m)} \sim \text{Inv-Gamma}(a_R^*, b_R^{*^{(m)}})$
    \STATE \quad Recompute likelihood $\mathcal{L}^{(m)}$ using fixed trajectories with updated $\sigma_R^{2(m)}$
    \STATE

    \STATE \textbf{Step 2: Metropolis-Hastings for $\phi$ (using fixed trajectory)}
    \STATE \quad Propose $\phi^*$ from log-normal random walk: $\log(\phi^*) \sim \log(\phi^{(m-1)}) + \mathcal{N}(0, \sigma_{\phi_p}^2)$

    \STATE \quad Recompute likelihood $\mathcal{L}^*$ of \emph{same fixed trajectory} under proposed $\phi^*$ (with $\sigma_R^{2(m)}$)
    \STATE \quad Accept/reject $\phi^*$; if accepted, update $\phi^{(m)} = \phi^*$ and $\mathcal{L}^{(m)} = \mathcal{L}^*$
    \STATE
    \STATE \textbf{Step 3: Metropolis-Hastings for $\gamma$ (using fixed trajectory)}
    \STATE \quad Propose $\gamma^*$ from log-normal random walk: $\log(\gamma^*) \sim \log(\gamma^{(m-1)}) + \mathcal{N}(0, \sigma_{\gamma_p}^2)$
   \STATE \quad Recompute likelihood $\mathcal{L}^*$ of \emph{same fixed trajectory} under proposed $\gamma^*$
    \STATE \quad Accept/reject $\gamma^*$; if accepted, update $\gamma^{(m)} = \gamma^*$ and $\mathcal{L}^{(m)} = \mathcal{L}^*$
    \STATE
    \STATE \textbf{Step 4: Metropolis-Hastings for $\beta$ (using fixed trajectory)}
    \STATE \quad Propose $\beta^*$ from discrete uniform: $\beta^* \sim \beta^{(m-1)} + \text{DU}\{-s, \ldots, s\}$
    \STATE \quad Recompute likelihood $\mathcal{L}^*$ of \emph{same fixed trajectory} under proposed $\beta^*$
    \STATE \quad Accept/reject $\beta^*$; if accepted, update $\beta^{(m)} = \beta^*$ and $\mathcal{L}^{(m)} = \mathcal{L}^*$
    \STATE
    \STATE \textbf{Phase 2: Trajectory Imputation}
    \STATE \quad Generate new complete trajectories $\{\mathbf{X}_j^{(m)}, \textbf{D}_j^{(m)}, \boldsymbol{\theta}_j^{(m)}, \textbf{d}_j^{(m)}\}_{j=1}^{J}$ using updated $\boldsymbol{\Omega}^{(m)}$
    \STATE \quad Recompute likelihood $\mathcal{L}^{(m)}$ using new trajectories with $\boldsymbol{\Omega}^{(m)}$
    \STATE
\ENDFOR
\STATE
\STATE \textbf{Output:} Posterior samples for parameters $\{\boldsymbol{\Omega}^{(m)}\}_{m=1}^{N_{\text{iter}}}$, and trajectories $\{\mathbf{X}_j^{(m)}\}$, acceptance rates for $\phi$, $\gamma$, and $\beta$
\end{algorithmic}
\end{algorithm}
\section{Oracle Simulation Study}\label{sec:oracle}

To validate the inference framework, we conduct an oracle simulation study using a synthetic receiver network and synthetic fish trajectories generated under known parameter values. The exercise allows direct evaluation of parameter recovery and predictive coverage against ground truth.

\subsection{Synthetic Receiver Network}\label{sec:oracle_receivers}

To demonstrate that the methodology generalizes beyond the specific receiver configuration used in the cobia application, we generate a synthetic receiver network that mimics the spatial characteristics of arrays deployed in Chesapeake Bay. The network generation algorithm has four objectives: (i) spatial coverage of the study domain, (ii) minimum offshore placement to ensure receivers remain in water, (iii) sufficient inter-receiver spacing to avoid overlapping detection zones, and (iv) spatial dispersion across the study region.

Let $\mathcal{D} \subset \mathbb{R}^2$ denote the geographic study domain bounded by longitude $[-76.30, -76.07]$ and latitude $[37.92, 38.09]$, and let $\mathcal{C}$ represent the coastline geometry. The generation proceeds through four steps.

\textbf{Step 1: Randomized grid generation.} Generate candidate receiver locations on a regular grid of resolution $\delta = 0.02^{\circ}$ (approximately $2$--$2.5$ km), then add uniform random jitter to each grid point:
\begin{equation}
\mathbf{r}_i = \mathbf{g}_i + \boldsymbol{\epsilon}_i, \qquad \boldsymbol{\epsilon}_i \sim \mathcal{U}([-\alpha\delta, \alpha\delta] \times [-\alpha\delta, \alpha\delta]),
\end{equation}
where $\mathbf{g}_i$ is the $i$-th regular grid point and $\alpha = 0.6$ controls jitter intensity.

\textbf{Step 2: Offshore enforcement.} For each candidate point $\mathbf{r}_i$, we compute the minimum distance to the coastline boundary $\mathcal{C}$ and retain only points satisfying $d(\mathbf{r}_i, \mathcal{C}) \geq d_{\min} = 2000\;\text{m}$.

\textbf{Step 3: Minimum receiver spacing.} To prevent overlapping detection zones, candidate points within $700$ m of any retained receiver are sequentially removed.

\textbf{Step 4: Stratified spatial sub-sampling.} The candidate set typically contains many more points than needed. To ensure receivers distribute across the entire study domain, we divide $\mathcal{D}$ into a $5 \times 5$ grid ($25$ sub-regions), and compute a target number of receivers per sub-region as $\lceil n_R / n_{\text{occ}} \rceil$, where $n_R = 30$ is the target total and $n_{\text{occ}}$ is the number of occupied sub-regions. From each occupied sub-region we randomly select up to this target, then prune the combined selection back to exactly $n_R = 30$ if necessary.

\begin{figure}[H]
    \centering
    \includegraphics[width=0.75\columnwidth]{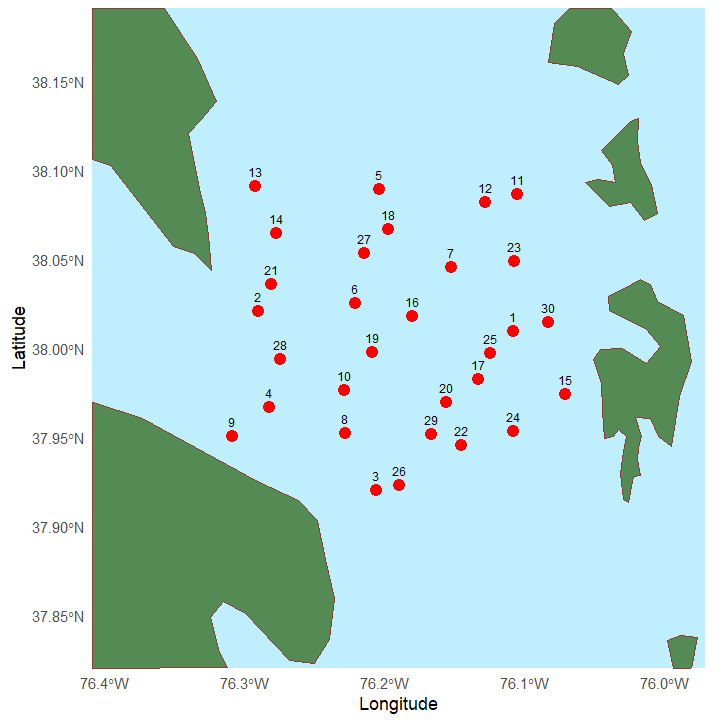}
    \caption{Synthetic receiver network (red points) on the Chesapeake Bay study region.}
    \label{fig:synth_recv}
\end{figure}

The resulting synthetic network of $30$ receivers is shown in Figure~\ref{fig:synth_recv}.

\subsection{Synthetic Trajectory Generation}\label{sec:oracle_traj}

For each synthetic fish, the trajectory is generated in two stages: a sequence of receivers is selected to serve as detection endpoints, then intermediate (unobserved) locations are generated within each segment.

\subsubsection*{Receiver sequence selection}

For each fish we select $n_d \sim \text{DU}\{2, 6\}$ receivers as the detected locations. We first randomly select an initial receiver $\mathbf{R}_1$, then at each subsequent step $1 < k < n_d$, we construct a candidate set and probabilistically pick the next receiver based on its proximity to a movement axis.

Let $\mathbf{C}$ denote the centroid of the receiver array,
\begin{equation}\label{eq:oracle_center}
\mathbf{C} = \left( \frac{1}{N_R} \sum_{i=1}^{N_R} R_i^{(1)}, \; \frac{1}{N_R} \sum_{i=1}^{N_R} R_i^{(2)} \right),
\end{equation}
and let $\mathscr{L}_k$ be the line connecting the current receiver $\mathbf{R}_{k-1}$ to the centroid $\mathbf{C}$:
\begin{equation}\label{eq:oracle_line}
\mathscr{L}_k: \quad y = m_k x + b_k, \qquad m_k = \frac{C^{(2)} - R_{k-1}^{(2)}}{C^{(1)} - R_{k-1}^{(1)}}, \quad b_k = R_{k-1}^{(2)} - m_k R_{k-1}^{(1)}.
\end{equation}
For each candidate receiver $\mathbf{R}_j$ we compute the perpendicular distance $d_j^{p}$ to $\mathscr{L}_k$ and the geographic distance $d_j^{g}$ to the current position. Candidates must satisfy a minimum perpendicular distance (preventing perfectly straight paths) and a maximum geographic distance (preventing unrealistically long segments):
\begin{equation}\label{eq:oracle_constr}
\mathcal{C}_k = \left\{ \mathbf{R}_j \in \mathcal{R} \setminus \{\mathbf{R}_{1}, \ldots, \mathbf{R}_{k-1}\} \,:\, d_j^{p} \geq \delta_{\min} \text{ and } d_j^{g} \leq d_{\max} \right\}.
\end{equation}
We set $\delta_{\min} = 0.05^{\circ}$ ($\approx 5.5$ km) and $d_{\max} = 25$ km, calibrated through pilot simulations.

\begin{figure}[H]
  \centering
  \includegraphics[width=0.95\textwidth]{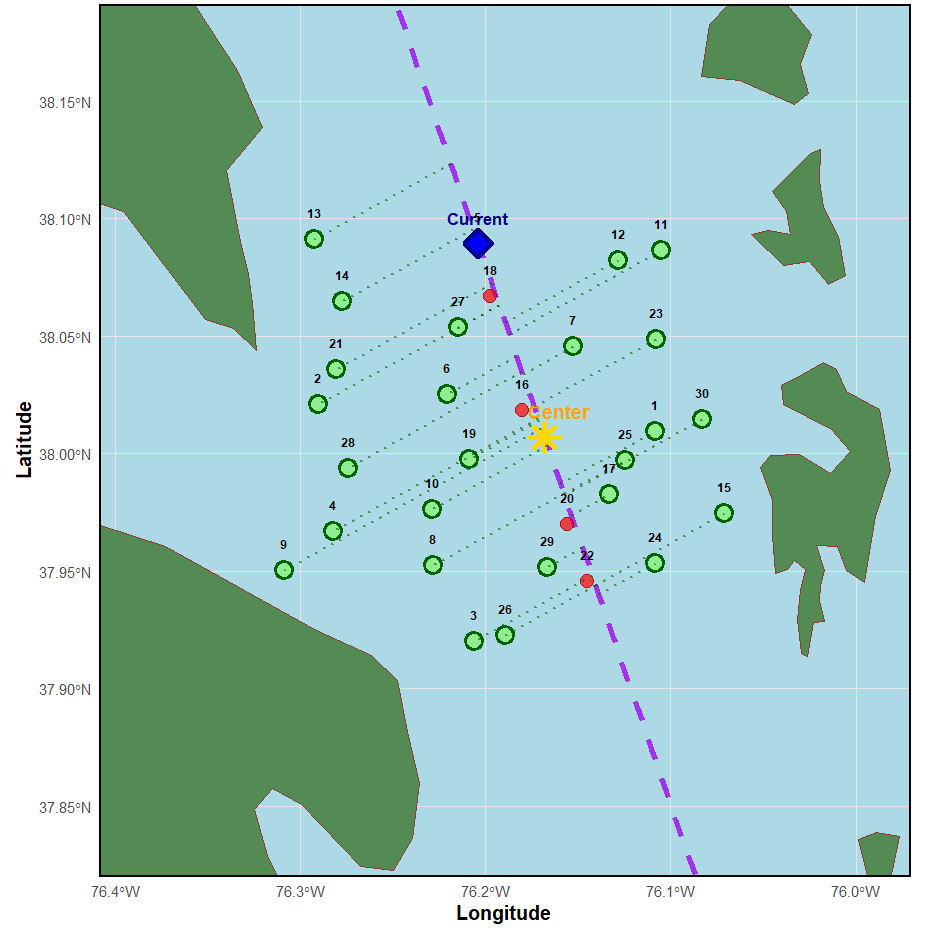}
  \caption{Receiver sequence selection mechanism showing the movement-axis logic. The purple dashed line is the directional axis from the current receiver (blue diamond, ``Current'') toward the network centroid (gold star, ``Center''). Green circles indicate valid candidate receivers, red circles invalid candidates. Green dotted lines show perpendicular distances from valid candidates to the movement axis.}
  \label{fig:movement_axis}
\end{figure}

The next receiver is selected with probability inversely proportional to perpendicular distance:
\begin{equation}\label{eq:oracle_sel}
p(\mathbf{R}_j \mid \mathbf{R}_{k-1}) = \begin{cases}
\displaystyle\frac{d_{\max}^{p} - d_j^{p}}{\sum_{\ell \in \mathcal{C}_k} (d_{\max}^{p} - d_{\ell}^{p})} & \text{if } \mathbf{R}_j \in \mathcal{C}_k, \\
0 & \text{otherwise},
\end{cases}
\end{equation}
where $d_{\max}^{p} = \max_{j \in \mathcal{C}_k} d_j^{p}$. If $\mathcal{C}_k$ becomes empty, the algorithm restarts with a new initial receiver. Figure~\ref{fig:movement_axis} illustrates the mechanism.

\subsubsection*{Intermediate location generation}

Given a sequence of $n_d$ receivers defining $n_d - 1$ segments, intermediate (unobserved) locations within each segment are generated via the von Mises movement model from Section~\ref{sec:movement}. The number of intermediate points per segment is determined by a binomial distribution:
\begin{equation}
n_k \sim \text{Binomial}(n_{\max}, p_k), \qquad p_k = \min(p_{\max}, \rho \cdot d_k),
\end{equation}
where $d_k$ is the segment distance in kilometers, $\rho$ controls the expected number of intermediate points per kilometer, $p_{\max}$ caps the probability, and $n_{\max}$ caps the number of intermediate points. We set $\rho = 0.05$, $p_{\max} = 0.80$, $n_{\max} = 6$. For a typical segment of $10$ km, this yields $p_k = 0.50$ and an expected gap of $\mathbb{E}[n_k] = 3$ intermediate points, consistent with moderate gaps typical of acoustic telemetry.

Given $n_k$, the actual trajectory is generated sequentially using the von Mises angular noise model~\eqref{eq:vonmises} and distance model~\eqref{eq:distance}, with spatial constraints enforced through segment-based rejection. The true parameter values are
\begin{equation*}
\boldsymbol{\Omega}^{\text{true}} = \left(\sigma_R^2 = 2.19 \times 10^{-6}, \; \phi = 0.25, \; \gamma = 0.05, \; \beta = 6\right),
\end{equation*}
chosen based on prior predictive analyses in \citep{ahmadian2026}.

\begin{figure}[H]
    \centering
    \includegraphics[width=0.85\columnwidth]{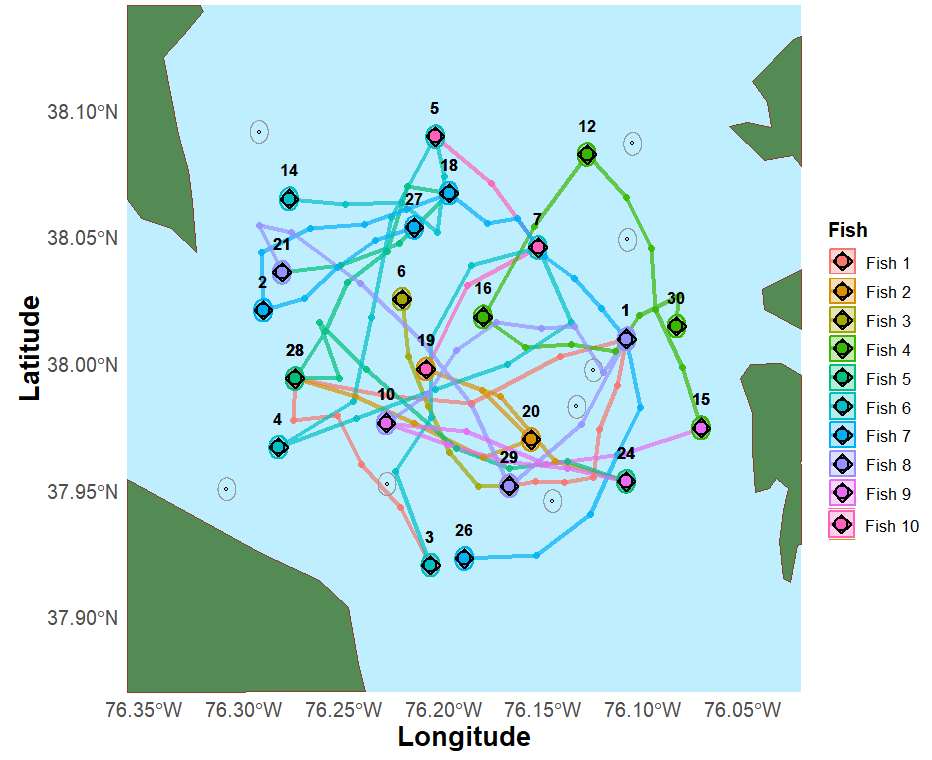}
    \caption{Oracle trajectories for $10$ synthetic fish generated using true parameters $\boldsymbol{\Omega}^{\text{true}}$. Diamonds indicate detected locations (activated receivers); intermediate points show the true unobserved positions. Different colors distinguish individual fish.}
    \label{fig:oracle_traj}
\end{figure}

We generate trajectories for $J = 15$ synthetic fish, with each fish having a randomly selected number of detections drawn from $\text{DU}\{3, 4, 5, 6\}$. For each fish the generation algorithm uses automatic retry logic (up to $5$ attempts) to handle infeasible receiver sequences. The resulting dataset contains complete ground-truth trajectories alongside the corresponding detection records, enabling direct comparison between imputed and true positions. Figure~\ref{fig:oracle_traj} shows representative oracle trajectories.

\subsection{Bayesian Inference on Synthetic Data}\label{sec:oracle_inference}

We apply the hybrid Gibbs--Metropolis-Hastings algorithm of Section~\ref{sec:mcmc} and assess whether it can recover the true parameter values from the observed detection data alone.

\subsubsection*{MCMC configuration}

We run the algorithm for $N_{\text{iter}} = 20{,}000$ iterations and discard the first $2{,}000$ as burn-in. Initial values are
\[
\boldsymbol{\Omega}^{(0)} = \left(\sigma_R^{2(0)} = 2.19 \times 10^{-6}, \; \phi^{(0)} = 2.0, \; \gamma^{(0)} = 0.1, \; \beta^{(0)} = 6\right).
\]
The weakly informative priors are
\begin{itemize}
\item $\sigma_R^2 \sim \text{Inv-Gamma}(a_R = 3, b_R = 2.98 \times 10^{-6})$,
\item $\log(\phi) \sim \mathcal{N}(\mu_\phi = 0.8, \sigma_\phi = 1)$,
\item $\log(\gamma) \sim \mathcal{N}(\mu_\gamma = -3, \sigma_\gamma = 1)$,
\item $\beta \sim \text{Poisson}(\lambda_\beta = 6)$.
\end{itemize}
The MH proposal standard deviations are $\sigma_{\phi_p} = 0.10$ for $\phi$, $\sigma_{\gamma_p} = 0.005$ for $\gamma$, and step size $s = 1$ for $\beta$. These values were calibrated through pilot runs to achieve acceptance rates in the recommended range.

\subsection{Results}

We employ three complementary evaluations: (i) parameter recovery via a train-test split, (ii) predictive coverage via posterior predictive credible regions, and (iii) likelihood-ranking validation via exclusion analysis. We also report spatial accuracy in RMSE.

\subsubsection{Parameter recovery (training set)}

We use $10$ of the $15$ synthetic fish as a training set and run the sampler for $20{,}000$ iterations. Table~\ref{tab:mcmc_diag} reports the MH acceptance rates; all fall within the recommended $20$--$50\%$ range, indicating well-tuned proposals.

\begin{table}[H]
\centering
\caption{MH acceptance rates on the synthetic training set.}
\label{tab:mcmc_diag}
\begin{tabular}{lc}
\toprule
Parameter & Acceptance rate \\
\midrule
$\phi$ & 33\% \\
$\gamma$ & 46\% \\
$\beta$ & 26\% \\
\bottomrule
\end{tabular}
\end{table}

\begin{figure}[H]
    \centering
    \includegraphics[width=\columnwidth]{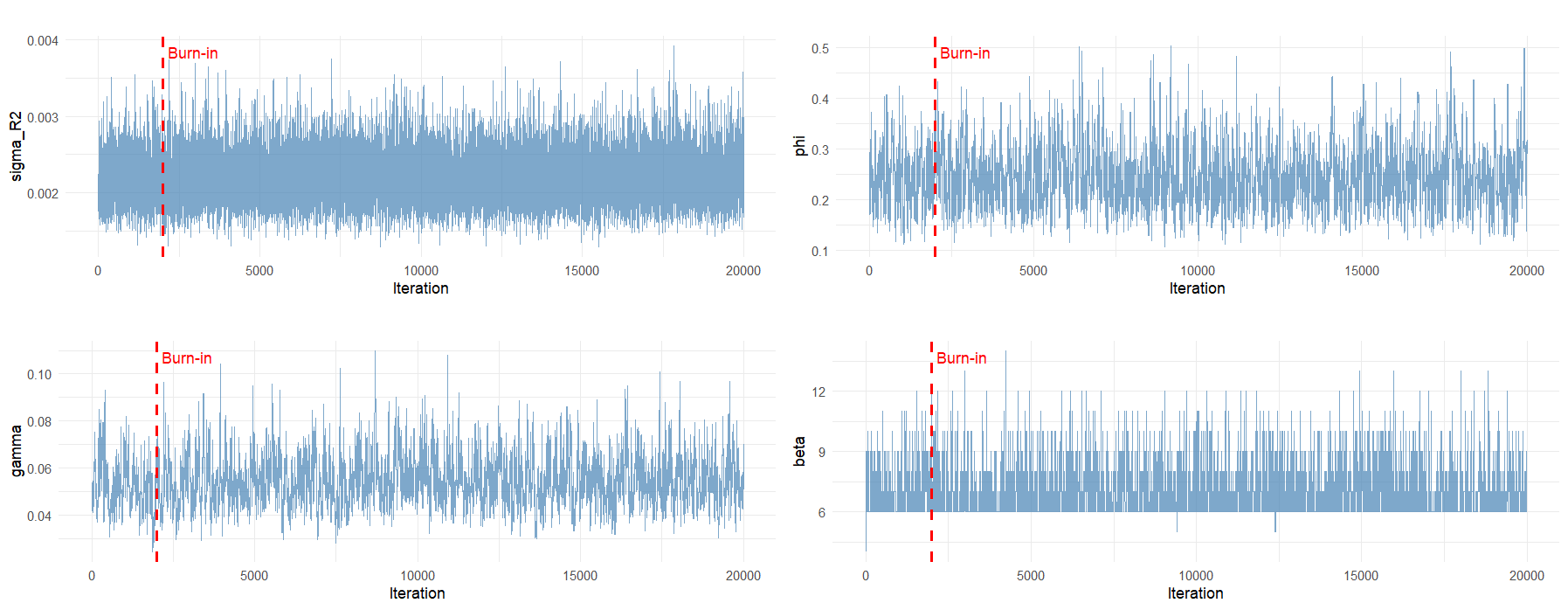}
    \caption{Trace plots for $(\sigma_R^2, \phi, \gamma, \beta)$ across $20{,}000$ MCMC iterations on the synthetic training set. The vertical red dashed line marks the end of the $2{,}000$-iteration burn-in.}
    \label{fig:trace_synth}
\end{figure}

Figure~\ref{fig:trace_synth} displays trace plots for the four parameters, showing good mixing after a $2{,}000$-iteration burn-in.

Table~\ref{tab:param_recovery} summarizes the posterior estimates against the true values. All four parameters are successfully recovered, with the true value contained in each $95\%$ credible interval. While the posterior mean for $\beta$ is slightly biased upward ($6.89$ versus the true $6$), the true value falls well within the credible interval $(6, 10)$.

\begin{table}[H]
\centering
\caption{Posterior summaries and true parameter values on the synthetic training set ($18{,}000$ post-burn-in samples). CI = credible interval.}
\label{tab:param_recovery}
\begin{tabular}{lcccc}
\toprule
Parameter & True value & Posterior mean & Posterior SD & 95\% CI \\
\midrule
$\sigma_R^2$ & $2.19 \times 10^{-6}$ & $2.47 \times 10^{-6}$ & $2.02 \times 10^{-7}$ & $(2.07 \times 10^{-6}, \; 2.87 \times 10^{-6})$ \\
$\phi$       & $0.25$ & $0.2484$ & $0.0612$ & $(0.1497, \; 0.3864)$ \\
$\gamma$     & $0.05$ & $0.0546$ & $0.0106$ & $(0.0365, \; 0.0780)$ \\
$\beta$      & $6$    & $6.89$   & $1$      & $(6, \; 10)$ \\
\bottomrule
\end{tabular}
\end{table}

\subsubsection{Predictive coverage (test set)}

We apply the posterior parameter estimates from the training set to impute trajectories for the $5$ withheld test fish. Because these fish were not used during inference, this provides an unbiased assessment of the model's ability to reconstruct unobserved locations. We use a segment-based coverage criterion: a segment is counted as ``fully covered'' only if all true locations within it lie inside the constructed credible region.

\textbf{Procedure.} For each test fish:
\begin{enumerate}
\item Generate $N = 2{,}000$ posterior predictive trajectories using the estimated parameters.
\item Rank trajectories by their likelihood, retaining the top $100(1-\delta)\%$ as the most probable set.
\item At each segment $s$ of each trajectory, construct a spatial credible region $\mathcal{H}_s^{(1 - \delta)}$ as the concave hull ($\alpha$-shape) of the imputed locations from the most probable set.
\item Declare segment $s$ fully covered if all true locations within $s$ fall inside $\mathcal{H}_s^{(1 - \delta)}$.
\end{enumerate}
We use concave rather than convex hulls because concave hulls can accommodate inward indentations and so provide a tighter representation of the posterior predictive distribution. The concavity parameter is set to $\alpha = 1.5$, producing moderately concave shapes that balance tightness with computational stability; lower values produce tighter shapes while higher values approach convex hulls \citep{chap4_3}.

The coverage rate for each fish is
\begin{equation}\label{eq:coverage_rate}
\text{Coverage Rate} = \frac{1}{n_{\text{seg}}} \sum_{s \in \mathcal{S}} \mathbf{I}\!\left(\mathbb{X}_{s}^{\text{true}} \in \mathcal{H}_s^{0.9}\right),
\end{equation}
where $\mathcal{S}$ is the set of segments, $n_{\text{seg}} = |\mathcal{S}|$, $\mathbb{X}_{s}^{\text{true}}$ is the set of true locations in segment $s$, and $\mathbf{I}(\cdot)$ is the indicator.

\begin{figure}[H]
    \centering
    \subfigure[Test Fish 2: 50\% segment coverage]{
      \includegraphics[width=0.7\textwidth]{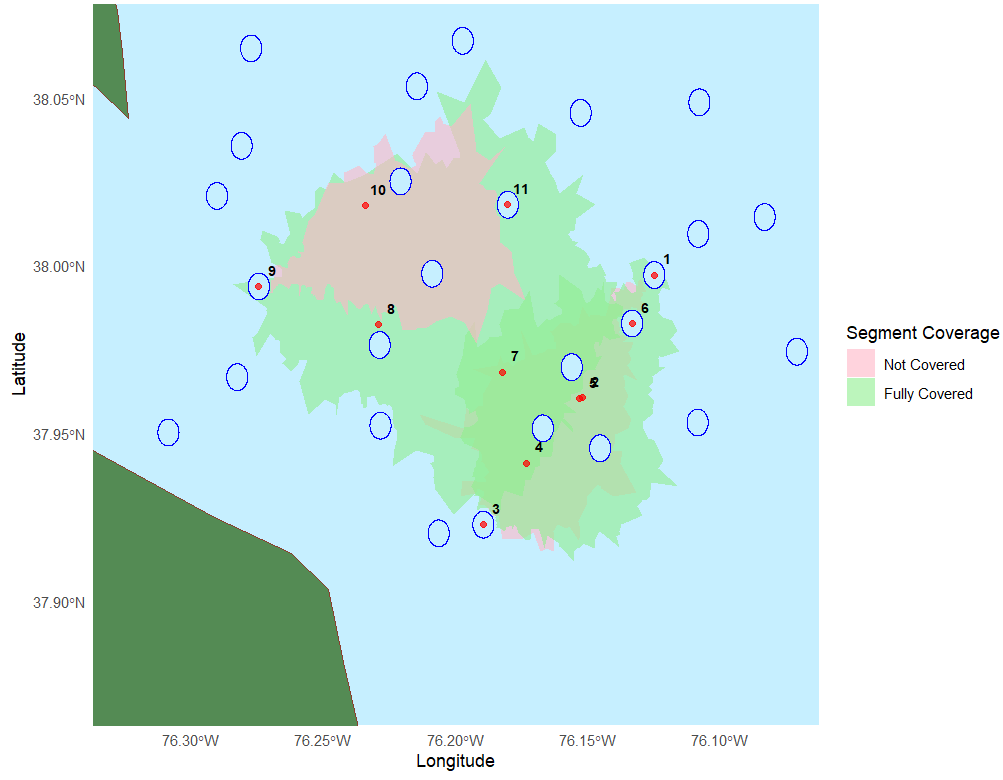}
      \label{fig:fish2_seg}
    }
    \\
    \subfigure[Test Fish 4: 100\% segment coverage]{
      \includegraphics[width=0.7\textwidth]{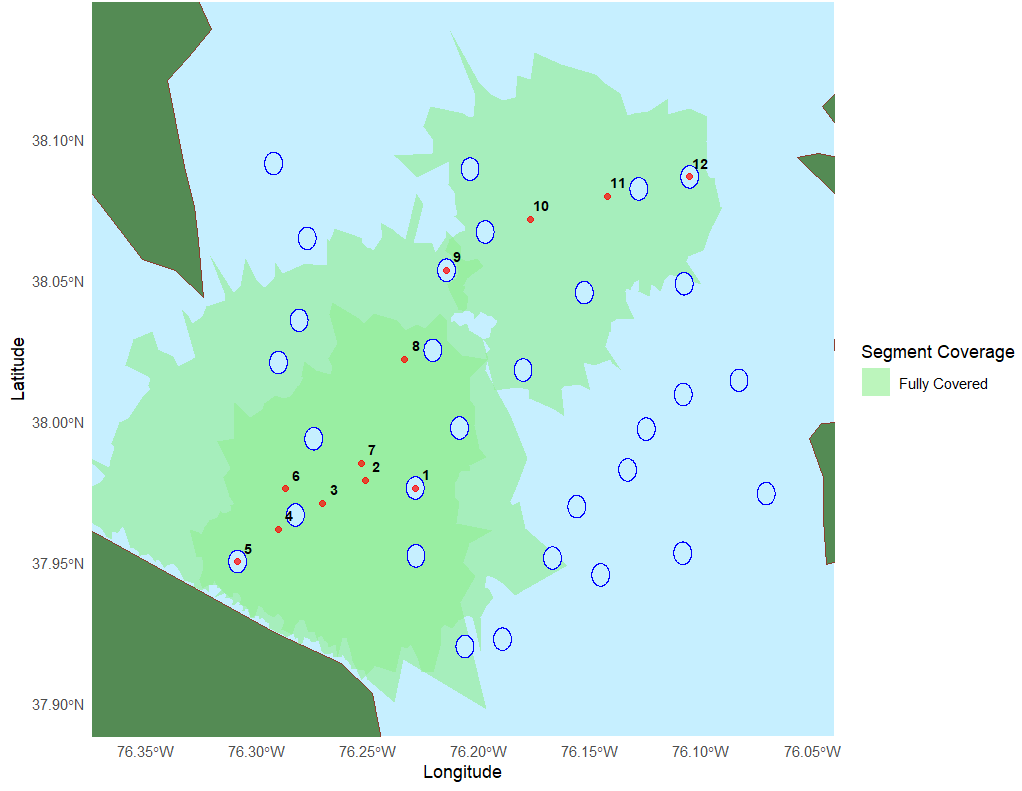}
      \label{fig:fish4_seg}
    }
    \caption{Segment-based credible regions for two test fish. Green shaded regions indicate segments where all true locations are contained within the $90\%$ concave hull (fully covered); pink regions indicate segments where at least one true location lies outside the hull. Red points are true oracle locations and blue circles are receivers. Fish 2 shows mixed coverage with two of four segments fully captured; Fish 4 shows complete coverage across all segments.}
    \label{fig:seg_cov}
\end{figure}

\textbf{Results.} Using $90\%$ credible regions (Table~\ref{tab:test_cov}), three of the five test fish achieve $100\%$ segment coverage, one achieves $50\%$, and one fails. The overall coverage rate across all $12$ test segments is $75\%$, somewhat below the nominal $90\%$. We attribute this gap primarily to the tightness of the concave-hull representation: with a larger $\alpha$ or a convex hull, the coverage rate would be expected to rise toward the nominal level. Figure~\ref{fig:seg_cov} illustrates the variation: Fish $2$ shows mixed coverage with two of four segments fully captured, while Fish $4$ achieves complete coverage across all three segments.

\begin{table}[ht]
\centering
\caption{Predictive coverage on the $5$ test fish using $90\%$ credible regions from $N = 2{,}000$ posterior predictive trajectories.}
\label{tab:test_cov}
\begin{tabular}{lccc}
\toprule
Fish ID & Total segments & Segments fully covered & Coverage rate (\%) \\
\midrule
Test Fish 1 & 1  & 1 & 100 \\
Test Fish 2 & 4  & 2 & 50 \\
Test Fish 3 & 3  & 3 & 100 \\
Test Fish 4 & 3  & 3 & 100 \\
Test Fish 5 & 1  & 0 & 0 \\
\midrule
\textbf{Overall} & 12 & 9 & 75 \\
\bottomrule
\end{tabular}
\end{table}

\subsubsection{Exclusion analysis}

We further validate the likelihood-based ranking procedure used to construct credible regions. The construction relies on ranking posterior trajectory samples by their likelihood values and selecting the top $(1-\delta)\%$ as the ``most probable'' set. If the likelihood meaningfully reflects trajectory plausibility, we expect the bottom $\delta\%$ of trajectories to fall outside the spatial region defined by the top $(1-\delta)\%$.

\textbf{Procedure.} For each fish $j$:
\begin{enumerate}
\item For each segment $s$, construct the concave hull $\mathcal{H}_s^{(1-\delta)}$ from imputed locations across all missing time steps within $s$ for the top $(1-\delta)\%$ of trajectories.
\item For each trajectory $k$ in the bottom $\delta\%$ and each segment $s$, classify segment $s$ of trajectory $k$ as \emph{excluded} if at least one imputed location falls outside $\mathcal{H}_s^{(1-\delta)}$:
\[
E_{k,s}^{(j)} = \mathbf{1}\!\left\{\exists\, t \in \tau_{M_j} \cap s : \mathbf{X}_{t,k}^{(j)} \notin \mathcal{H}_s^{(1-\delta)}\right\}.
\]
\item The fish-level exclusion rate is the fraction of these (trajectory $\times$ segment) pairs classified as excluded:
\[
E^{(j)} = \frac{1}{|\mathcal{I}_\delta| \cdot |\mathcal{S}_j|} \sum_{k \in \mathcal{I}_\delta} \sum_{s \in \mathcal{S}_j} E_{k,s}^{(j)},
\]
where $\mathcal{I}_\delta$ is the index set of the bottom $\delta\%$ of trajectories.
\end{enumerate}

\begin{figure}[H]
    \centering
    \subfigure[Test Fish 4: 11.5\% exclusion rate]{
      \includegraphics[width=0.55\textwidth]{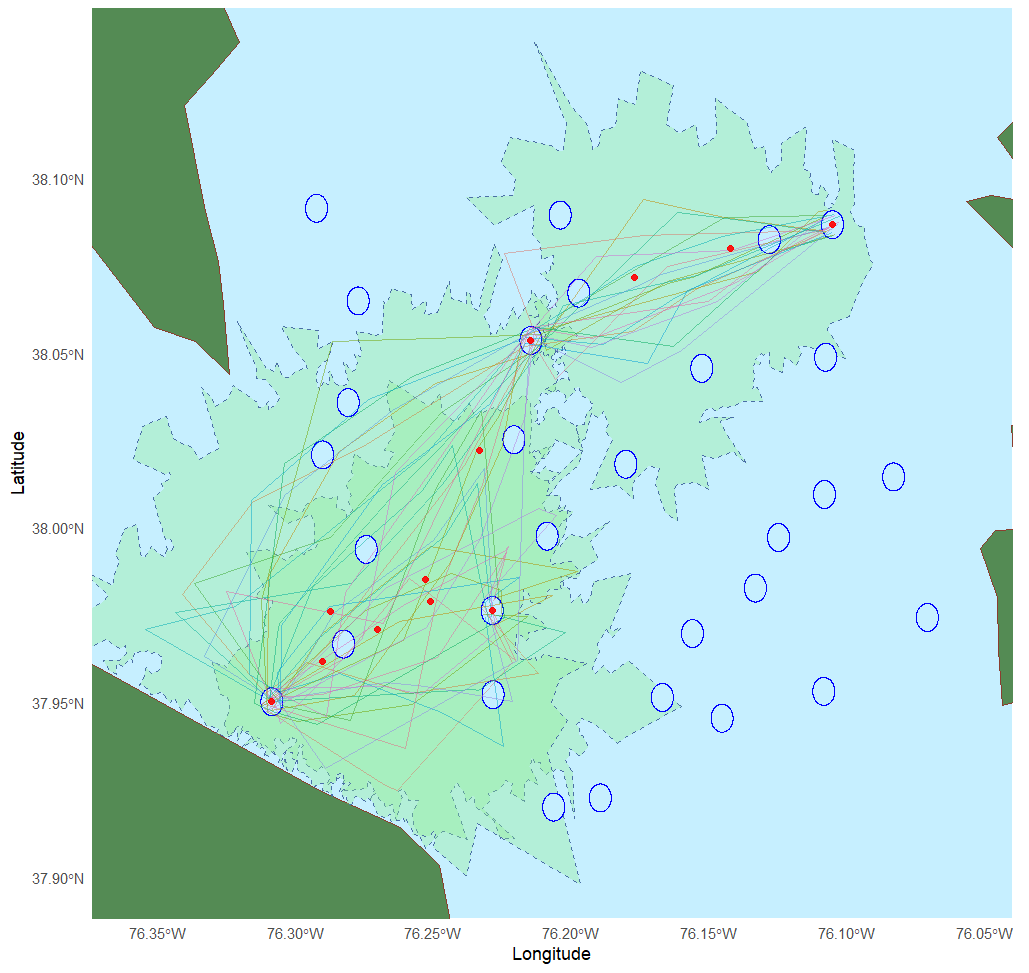}
      \label{fig:fish4_excl}
    }
    \\
    \subfigure[Test Fish 5: 60.4\% exclusion rate]{
      \includegraphics[width=0.55\textwidth]{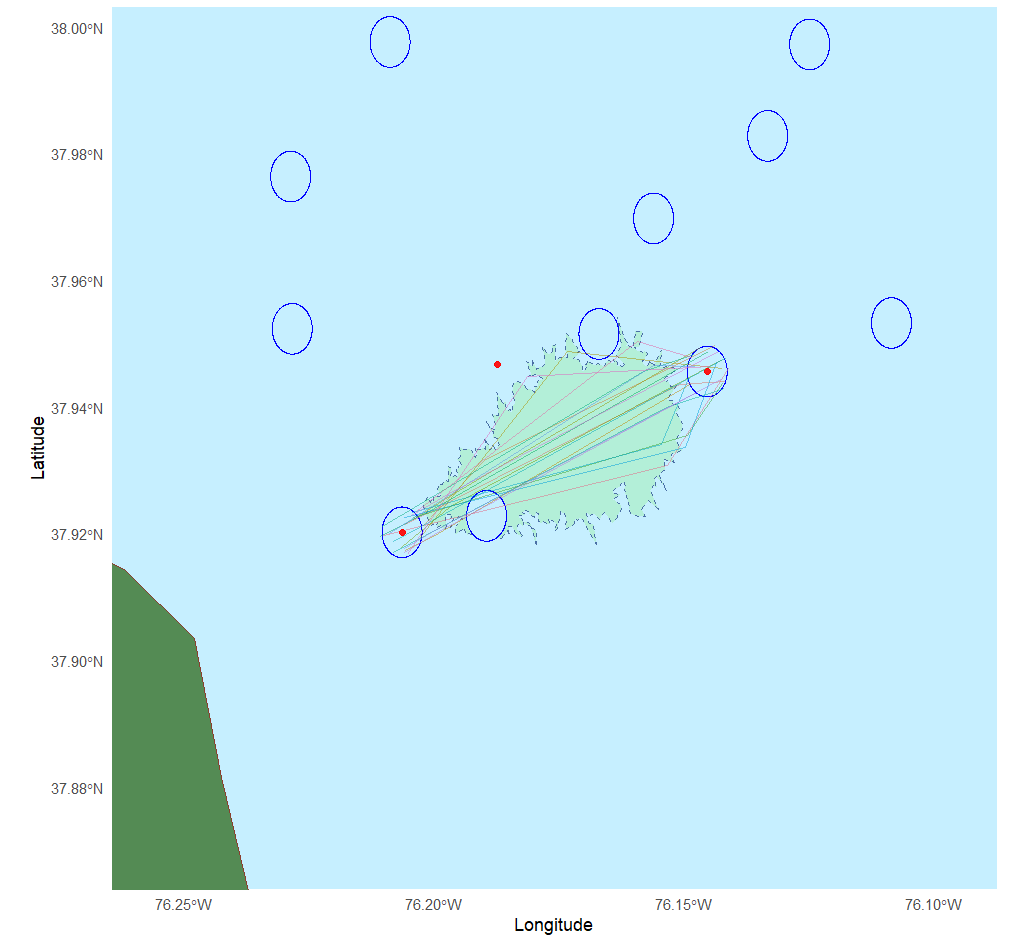}
      \label{fig:fish5_excl}
    }
    \caption{Visualization of the $20$ least probable trajectories for Test Fish 4 (a) and Test Fish 5 (b). Colored lines show individual trajectories from the bottom $10\%$ (least probable set). The green shaded region is the $90\%$ credible region constructed from the most probable trajectories; red points indicate true trajectory locations. Fish 4 has a wider credible region within which most low-likelihood trajectories remain, while Fish 5's tighter region results in many low-likelihood trajectories exiting the hull.}
    \label{fig:exclusion}
\end{figure}

Figure~\ref{fig:exclusion} illustrates the spatial relationship between the credible region and low-likelihood trajectories for two fish with contrasting exclusion rates. Table~\ref{tab:exclusion} reports the exclusion rates for all five test fish.

\begin{table}[H]
\centering
\caption{Exclusion analysis on the test set. For each fish, the exclusion rate is computed over all (low-likelihood trajectory $\times$ segment) pairs, using $90\%$ credible regions from $5{,}000$ posterior trajectories.}
\label{tab:exclusion}
\begin{tabular}{lcccc}
\toprule
Fish ID & Segments & Excluded pairs & Total pairs & Exclusion rate (\%) \\
\midrule
Test Fish 1 & 1 & 434   & 500   & 86.8 \\
Test Fish 2 & 4 & 443   & 2{,}000 & 22.2 \\
Test Fish 3 & 3 & 161   & 1{,}500 & 10.7 \\
Test Fish 4 & 3 & 172   & 1{,}500 & 11.5 \\
Test Fish 5 & 1 & 302   & 500   & 60.4 \\
\midrule
\textbf{Overall} & 12 & 1{,}512 & 6{,}000 & 25.2 \\
\bottomrule
\end{tabular}
\end{table}

The exclusion rates vary considerably across fish, from $10.7\%$ (Fish 3) to $86.8\%$ (Fish 1), with an overall pooled rate of $25.2\%$ (the unweighted mean across fish is $38.3\%$). Fish 1 and Fish 5, which each have only a single segment, exhibit the highest rates --- their tight, single-segment credible regions effectively distinguish low- from high-likelihood trajectories. The three multi-segment fish show lower rates: longer gaps yield diffuse posterior predictive distributions, producing wider credible hulls that include even low-likelihood trajectories.

\subsubsection{Spatial accuracy (RMSE)}

We assess spatial accuracy via the root mean square error (RMSE) of imputed locations relative to the truth. For each missing time step $t$, we compute the Haversine distance from $\mathbf{X}_t^{\text{true}}$ to each of the $N = 2{,}000$ imputed locations $\hat{\mathbf{X}}_t^{(i)}$:
\begin{equation}
\text{RMSE}_t = \sqrt{\frac{1}{N} \sum_{i=1}^{N} d\!\left(\mathbf{X}_t^{\text{true}}, \hat{\mathbf{X}}_t^{(i)}\right)^2},
\end{equation}
where $d(\cdot, \cdot)$ is the Haversine distance.

\begin{table}[H]
\centering
\caption{Spatial accuracy on the test set using the top $90\%$ of $N = 2{,}000$ trajectories. RMSE values are in kilometers, averaged across missing time steps for each fish. Interval = mean $\pm$ SD.}
\label{tab:rmse}
\begin{tabular}{lccc}
\toprule
Fish ID & Missing steps & RMSE $\pm$ SD (km) & Interval (km) \\
\midrule
Test Fish 1 & 3 & $3.01 \pm 0.46$ & $(2.55, 3.47)$ \\
Test Fish 2 & 6 & $2.13 \pm 0.55$ & $(1.59, 2.68)$ \\
Test Fish 3 & 9 & $2.90 \pm 1.05$ & $(1.84, 3.95)$ \\
Test Fish 4 & 8 & $2.64 \pm 0.61$ & $(2.03, 3.26)$ \\
Test Fish 5 & 1 & $2.15 \pm 0$    & $(2.15, 2.15)$ \\
\midrule
\textbf{Overall} & 27 & $2.64 \pm 0.79$ & $(1.85, 3.43)$ \\
\bottomrule
\end{tabular}
\end{table}

The pooled RMSE of $2.64$ km (Table~\ref{tab:rmse}) indicates that imputed trajectories deviate from the truth by approximately $2$--$3$ km on average. The interval $(1.85, 3.43)$ km shows that RMSE values are relatively consistent across time steps and fish.

\section{Application to Cobia Acoustic Telemetry Data}\label{sec:realdata}

We apply the framework to real acoustic telemetry data from cobia (\emph{Rachycentron canadum}) tracked in Chesapeake Bay. Whereas the prior predictive simulations in \citep{ahmadian2026} demonstrated the model's capacity to generate ecologically plausible patterns, the present implementation leverages observed detection data to learn fish-specific movement characteristics through Bayesian inference. This transforms incomplete, spatially imprecise detection records into probabilistic representations of continuous movement paths.

\subsection{Dataset Construction}\label{sec:realdata_filter}

The dataset (described in detail in \citep{ahmadian2026}) contains detection records for $74$ cobia tagged between 2017 and 2023 by the Virginia Institute of Marine Science (VIMS), as part of ongoing research into cobia movement ecology along the U.S. Atlantic coast. We focus on detections within the Chesapeake Bay region and adjacent coastal waters of Virginia, where receiver density is sufficient to support trajectory reconstruction. The acoustic network consists of $46$ stationary receivers, each with a detection radius of approximately $500$ m. Each fish was implanted with an acoustic transmitter emitting a unique coded signal at regular intervals.

Not all fish trajectories are suitable for the inference framework. Trajectories with excessively long gaps between detections introduce substantial uncertainty, making imputation impractical. We therefore implement a multi-stage filtering procedure.

\subsubsection*{Gap-based assessment}

For each fish, we compute the gap between consecutive detections as the number of unobserved days. Gaps are classified as \emph{short} ($\leq 7$ days) or \emph{long} ($>7$ days). The seven-day threshold reflects the observation that when a fish goes undetected for more than a week, the set of plausible movement paths expands substantially and the assumption of directed movement becomes difficult to justify.

For each fish $j$, we compute a gap ratio,
\[
\text{GapRatio}_j = \frac{|\{g_{jt} : g_{jt} \leq 7\}|}{|\{g_{jt} : g_{jt} > 7\}|},
\]
and retain fish for which this ratio exceeds $1.5$. Fish failing this criterion exhibit sparse, irregular detection patterns that would require imputing over long temporal discontinuities, and are excluded.

\subsubsection*{Longest-segment filtering}

Even among fish passing the gap-ratio filter, detection records may contain extended unobserved intervals due to seasonal migration out of the Bay, transmitter failure, or excursions outside the receiver network. Rather than attempting to impute across such large discontinuities, we extract only the longest continuous segment from each fish's record. Table~\ref{tab:filt} summarizes the outcome.

\begin{table}[H]
\centering
\caption{Cobia filtering results.}
\label{tab:filt}
\begin{tabular}{lc}
\toprule
\textbf{Filtering stage} & \textbf{Number of fish} \\
\midrule
Initial dataset & $74$ \\
After gap-ratio filter and longest-segment extraction & $38$ \\
\bottomrule
\end{tabular}
\end{table}

\subsection{MCMC Results}\label{sec:realdata_mcmc}

\begin{figure}[H]
    \centering
    \includegraphics[width=0.9\textwidth]{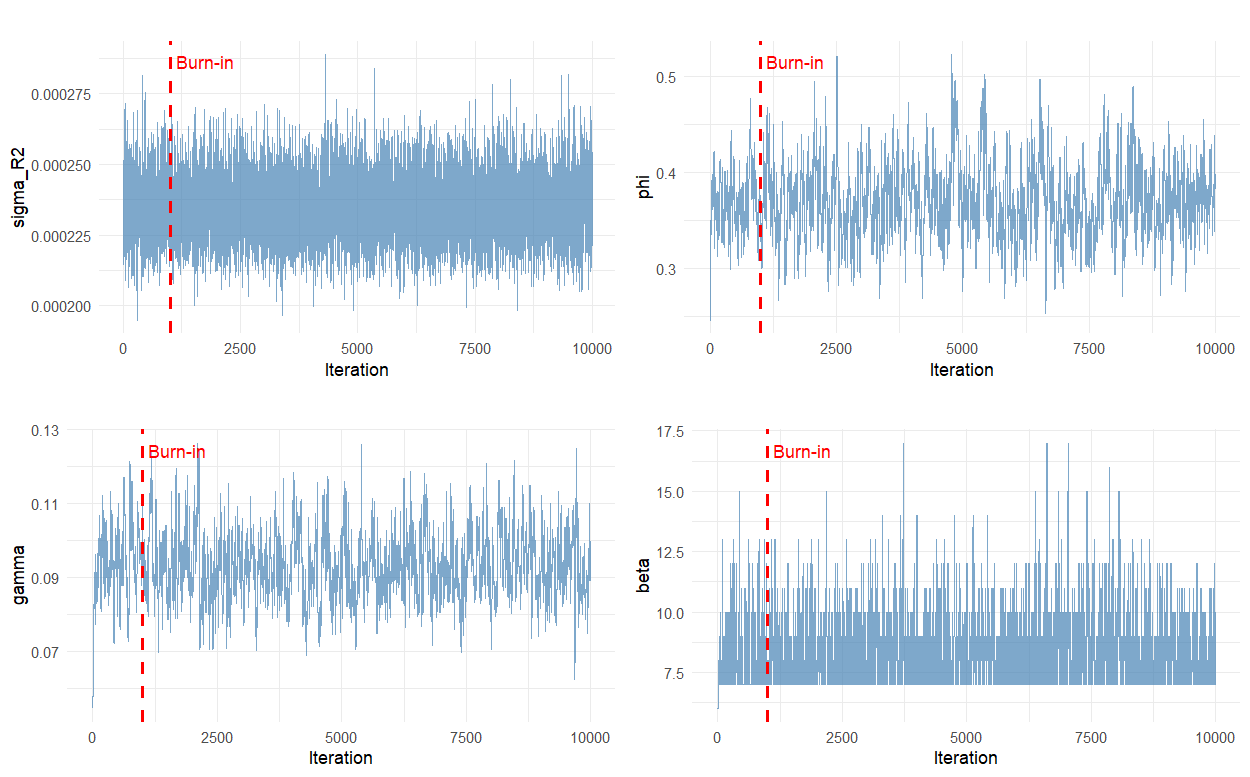}
    \caption{Trace plots for model parameters $(\sigma_R^2, \phi, \gamma, \beta)$ estimated from $38$ cobia across $10{,}000$ MCMC iterations. The vertical red dashed line marks the end of the $1{,}000$-iteration burn-in.}
    \label{fig:trace_real}
\end{figure}

We apply the hybrid algorithm to the $38$ filtered cobia for $N_{\text{iter}} = 10{,}000$ iterations, discarding the first $1{,}000$ as burn-in. Table~\ref{tab:real_accept} reports MH acceptance rates, all within the recommended $20$--$50\%$ range \citep{ref69}. Figure~\ref{fig:trace_real} shows trace plots indicating stationarity in both mean and variance. The parameter $\sigma_R^2$ fluctuates around $5.7 \times 10^{-6}$; $\phi$ and $\gamma$ mix well around $0.22$ and $0.25$; $\beta$ explores integer values predominantly between $7$ and $10$.

\begin{table}[H]
\centering
\caption{MH acceptance rates on the real cobia dataset.}
\label{tab:real_accept}
\begin{tabular}{lc}
\toprule
Parameter & Acceptance rate \\
\midrule
$\phi$ & 45\% \\
$\gamma$ & 43\% \\
$\beta$ & 48\% \\
\bottomrule
\end{tabular}
\end{table}

Table~\ref{tab:real_post} summarizes the posterior estimates. We interpret each parameter in turn.

The posterior mean of $\sigma_R^2 = 5.67 \times 10^{-6}$ corresponds to $\sigma_R \approx 0.0024^{\circ}$, or approximately $264$ m, which falls within the receiver's effective detection radius of approximately $500$ m. Roughly $68\%$ of imputed detected locations therefore fall within $264$ m of the receiver center --- consistent with the standard deviation property of a normal distribution and indicating that the model appropriately captures detection uncertainty inherent in the acoustic system. Values substantially larger than $500$ m would suggest unrealistically large detection errors.

The estimate $\phi = 0.216$ indicates that step distance variance grows much less than linearly with remaining distance. This suggests that cobia have relatively consistent movement paces and more precise step lengths as they approach the destination. Values approaching $\phi = 1.0$ would indicate variance growing proportionally with distance, while values near zero would imply step variability independent of distance.

The estimate $\gamma = 0.252$ produces moderate concentration parameters in the von Mises distribution, allowing for directional variability while maintaining a general direction. This suggests cobia balance goal-directed navigation with sufficient flexibility to respond to local environmental conditions. Higher values would indicate tighter directional control; lower values would indicate weak directional preference.

The posterior median $\beta = 7$ suggests that segments with more than approximately seven unobserved days exhibit qualitatively different movement, transitioning from goal-directed to stochastic behavior. This is a behavioral change point: beyond one week, fish behavior becomes less predictable under the directed model. Values below $2$--$3$ days would suggest the fish deviates from goal-directed movement after even very brief gaps, which contradicts the premise of generally directed movement. Values above $14$--$21$ days would imply sustained directed movement over weeks without detection, inconsistent with observed behavioral flexibility.

The full posterior imputations for all $38$ fish are available as an interactive map at\\ \url{https://mahshidahmadian.github.io/Cobia_Movement_Maps_and_plots/chap4_all_fish_map.html}.

\begin{table}[H]
\centering
\caption{Posterior parameter estimates for $38$ cobia from $10{,}000$ MCMC iterations. SD = standard deviation; CI = credible interval.}
\label{tab:real_post}
\begin{tabular}{lccc}
\toprule
Parameter & Mean & SD & 95\% CI \\
\midrule
$\sigma_R^2$ & $5.67 \times 10^{-6}$ & $2.89 \times 10^{-7}$ & $(5.14 \times 10^{-6}, \; 6.26 \times 10^{-6})$ \\
$\phi$       & $0.216$ & $0.017$ & $(0.185, \; 0.253)$ \\
$\gamma$     & $0.252$ & $0.013$ & $(0.225, \; 0.279)$ \\
$\beta$      & $7$     & $1$     & $(7, \; 10)$ \\
\bottomrule
\end{tabular}
\end{table}

\section{Conclusion}\label{sec:conclusion}

We have developed a complete Bayesian inference framework for spatiotemporal trajectory imputation of acoustically tagged fish, extending the prior predictive movement model of \citep{ahmadian2026} into a fully inferential system that learns movement characteristics from observed detection data.

The framework addresses a challenge that is fundamentally distinct from satellite telemetry: acoustic telemetry data carry not only uncertainty about where a fish was during unobserved periods, but also hard spatial constraints on where it was not, namely, outside the detection zones of all inactivated receivers in the network.
This dual information structure (knowing both absence and presence) has received limited attention in the movement modeling literature. Pedersen and Weng \citep{Pedersen2013} incorporated detection and non-detection information through a different approach, but their framework does not enforce land avoidance or receiver exclusion as hard spatial constraints during trajectory generation. Our hybrid Gibbs-Metropolis-Hastings algorithm enforces both land barriers and receiver exclusion zones through segment-based rejection, ensuring that every imputed trajectory is consistent with the full observed record, including the receivers that did not activate.

The von Mises distribution for angular noise provides a principled treatment of circular movement directions, and the behavioral threshold $\beta$ allows the model to distinguish between short goal-directed gaps and longer unobserved periods where movement is less constrained.
Together, these design choices produce a model that is both statistically rigorous and ecologically interpretable,  one in which every parameter has a clear biological meaning and every algorithmic decision has a principled justification.

The oracle simulation study confirmed that the framework delivers on its inferential promise: it recovers true parameter values from detection data alone, and all four parameters were contained within their $95\%$ credible intervals.
The train-test evaluation produced an overall predictive coverage rate of $75\%$, and the likelihood-based ranking procedure further demonstrated that the posterior samples are meaningfully ordered and the most probable trajectories occupy spatially distinct regions from the least probable ones. This confirmed that the framework does not merely generate plausible paths but genuinely discriminates between them.

Applied to $38$ real cobia tracked in Chesapeake Bay, the approach produced well-mixed MCMC chains and ecologically interpretable parameter estimates. The estimated receiver dispersion of approximately $264$ meters falls well within the physical $500$-meter detection radius, the estimated behavioral threshold of $\beta = 7$ days aligns with known cobia movement patterns, and the posterior concentration parameter $\gamma = 0.252$ reflects the directional but variable movement behavior that field biologists observe in this species. 

These results carry practical significance for fisheries management in Chesapeake Bay. Cobia support important recreational and commercial fisheries along the Atlantic coast, and their seasonal use of Chesapeake Bay as a foraging and aggregation habitat makes understanding their fine-scale movement patterns a genuine management priority. The gaps between acoustic detections represent a blind spot; our framework is one way to transform those blind spots into probabilistic predictions. The trajectory reconstructions provide fisheries managers and stakeholders with spatially explicit estimates of cobia movement during unmonitored periods, grounded in each fish's own detection history and expressed with quantified uncertainty. 
This enables more informed decisions about where and when management interventions, such as seasonal closures, restrictions, or protected area designations, may be more effective. Looking ahead, our framework may provide a natural foundation for incorporating environmental covariates such as water temperature, salinity, and dissolved oxygen that are known to drive cobia habitat selection, opening the door to environmentally informed movement prediction at ecologically meaningful scales.

In summary, this paper delivers a novel, validated, and practically consequential statistical framework for acoustic telemetry data that produces outputs directly useful to the scientists and managers who are most concerned about this fish species.

\section*{Acknowledgments}

This work was supported by the Virginia Sea Grant Graduate Research Fellowship. The authors thank 
KC Weng
(Virginia Institute of Marine Science (VIMS)) for providing the cobia acoustic telemetry data
and input on this paper as a member of MA's PhD Committee.

\bibliographystyle{plain}
\bibliography{references}

\appendix

\section{Approximate Distributions}\label{chap4_AP1}
\subsection*{Expectations}

For $\mathbf{Z}_{t} =
\begin{bmatrix}
Z_{t}^{(1)} = \cos( \theta_{t}^* ) \\
Z_{t}^{(2)} = \sin( \theta_{t}^* )
\end{bmatrix}$:
\begin{align*}
    Z_{t}^{(1)} &= \cos \theta_{t}^* = \cos( \theta_{t} + \psi_{t}) \\
    &= \cos\theta_{t} \cos\psi_{t} - \sin \theta_{t} \sin \psi_{t} \\
    \mathbb{E}(Z_{t}^{(1)}) &= (\cos \theta_{t}) \mathbb{E}(\cos \psi_{t}) - (\sin \theta_{t}) \mathbb{E}(\sin \psi_{t}) \\
    &= \cos \theta_{t} \left[ \frac{I_1(\kappa_{t})}{I_0(\kappa_{t})} \right]
\end{align*}
and
\begin{align*}
    Z_{t}^{(2)} &= \sin \theta_{t}^* = \sin( \theta_{t} + \psi_{t}) \\
    &= \sin\theta_{t} \cos\psi_{t} + \cos \theta_{t} \sin \psi_{t} \\
    \mathbb{E}(Z_{t}^{(2)}) &= (\sin \theta_{t}) \mathbb{E}(\cos \psi_{t}) + (\cos \theta_{t}) \mathbb{E}(\sin \psi_{t}) \\
    &= \sin \theta_{t} \left[ \frac{I_1(\kappa_{t})}{I_0(\kappa_{t})} \right],
\end{align*}
because
\begin{align*}
 \mathbb{E}(\cos \psi_{t}) &= \int_{- \pi}^{\pi} \cos \psi_{t} \frac{\exp\{\kappa_{t} \cos(\psi_{t})\}}{2\pi I_0(\kappa_{t})} d\psi_{t}\\
 &= \frac{1}{2\pi I_0(\kappa_{t})} \int_{-\pi}^{\pi} \cos(\psi_{t}) e^{\kappa_{t} \cos(\psi_{t})} d\psi_{t}\\
&= \frac{1}{I_0(\kappa_{t})} \cdot \frac{1}{\pi} \int_{0}^{\pi} \cos(\psi_{t}) e^{\kappa_{t} \cos(\psi_{t})} d\psi_{t}\\
&= \frac{I_1(\kappa_{t})}{I_0(\kappa_{t})},
\end{align*}
and
\begin{align*}
 \mathbb{E}(\sin \psi_{t}) &= \int_{- \pi}^{\pi} \sin \psi_{t} \frac{\exp\{\kappa_{t} \cos(\psi_{t})\}}{2\pi I_0(\kappa_{t})} d\psi_{t}\\
 &= \int_{0}^{\pi} \sin \psi_{t} \frac{\exp\{\kappa_{t} \cos(\psi_{t})\}}{2\pi I_0(\kappa_{t})} d\psi_{t} + \int_{- \pi}^{0} \sin \psi \frac{\exp\{\kappa_{t} \cos(\psi_{t})\}}{2\pi I_0(\kappa_{t})} d\psi_{t} \\
 &= 0.
\end{align*}

\subsection*{Covariance matrix}

\begin{align*}
    \text{Var}(Z_{t}^{(1)}) &= \mathbb{E}(Z_{t}^{(1)^{2}}) - \mathbb{E}^{2}(Z_{t}^{(1)}) \\
    &= \frac{1}{2} \left[ 1 + \cos 2\theta_{t} \frac{I_2(\kappa_{t})}{I_0(\kappa_{t})} -2 \cos^{2} \theta_{t} \left(\frac{I_1(\kappa_{t})}{I_0(\kappa_{t})}\right)^{2} \right]
\end{align*}
\begin{align*}
    \text{Var}(Z_{t}^{(2)}) &= \mathbb{E}(Z_{t}^{(2)^{2}}) - \mathbb{E}^{2}(Z_{t}^{(2)}) \\
    &= \frac{1}{2} \left[ 1 - \cos 2\theta_{t} \frac{I_2(\kappa_{t})}{I_0(\kappa_{t})} - 2 \sin^{2} \theta_{t} \left(\frac{I_1(\kappa_{t})}{I_0(\kappa_{t})}\right)^{2} \right]
\end{align*}
\begin{align*}
     \text{Cov}(Z_{t}^{(1)}, Z_{t}^{(2)}) &= \mathbb{E}(Z_{t}^{(1)} Z_{t}^{(2)}) - \mathbb{E}(Z_{t}^{(1)})\mathbb{E}(Z_{t}^{(2)}) \\
    &= \sin \theta_{t} \cos \theta_{t} \left[ \left( \frac{I_2(\kappa_{t})}{I_0(\kappa_{t})} \right) - \left(\frac{I_1(\kappa_{t})}{I_0(\kappa_{t})}\right)^{2} \right]
\end{align*}
This is because
\begin{align*}
 \mathbb{E}(\cos^{2} \psi_{t}) &= \int_{- \pi}^{\pi} \cos^{2} \psi_{t} \frac{\exp\{\kappa_{t} \cos(\psi_{t})\}}{2\pi I_0(\kappa_{t})} d\psi_{t}\\
 &= \int_{- \pi}^{\pi} \frac{1}{2}(\cos 2\psi_{t} +1) \frac{\exp\{\kappa \cos(\psi_{t})\}}{2\pi I_0(\kappa_{t})} d\psi_{t}\\
 &= \frac{1}{2\pi I_0(\kappa_{t})} \int_{0}^{\pi} \cos(2\psi_{t}) e^{\kappa_{t} \cos(\psi_{t})} d\psi _{t}
 + \frac{1}{2\pi I_0(\kappa_{t})} \int_{0}^{\pi} e^{\kappa \cos(\psi_{t})} d\psi_{t} \\
&= \frac{1}{2} \left( 1 + \frac{I_2(\kappa_{t})}{I_0(\kappa_{t})} \right),
\end{align*}
\begin{align*}
 \mathbb{E}(\sin^{2} \psi) &= \int_{- \pi}^{\pi} \sin^{2} \psi_{t} \frac{\exp\{\kappa_{t} \cos(\psi_{t})\}}{2\pi I_0(\kappa)} d\psi_{t}\\
 &= \int_{- \pi}^{\pi} (1 - \cos^{2} \psi_{t}) \frac{\exp\{\kappa_{t} \cos(\psi_{t})\}}{2\pi I_0(\kappa_{t})} d\psi_{t}\\
 &= \int_{- \pi}^{\pi} \frac{\exp\{\kappa_{t} \cos(\psi_{t})\}}{2\pi I_0(\kappa_{t})} d\psi_{t} - \int_{- \pi}^{\pi} \cos^{2} \psi_{t} \frac{\exp\{\kappa_{t} \cos(\psi_{t})\}}{2\pi I_0(\kappa_{t})} d\psi_{t}\\
  &= \frac{1}{2} \left( 1 - \frac{I_2(\kappa_{t})}{I_0(\kappa_{t})} \right).
\end{align*}


\end{document}